\documentclass[sigconf,nonacm]{acmart}

\usepackage{xspace}
\usepackage{booktabs}
\usepackage{tabularx}
\usepackage{array}
\usepackage{graphicx}
\usepackage{subcaption}
\usepackage{color}
\usepackage{multirow}
\usepackage{changepage}
\usepackage{tikz}
\usepackage{amsmath}        %
\usepackage{algorithm}      %
\usepackage{algpseudocode}  %

\newcommand{\blockquote}[1]{%
  \par\vskip 0.7em\relax
  \begin{adjustwidth}{1em}{1em}%
    \itshape ``#1''%
  \end{adjustwidth}%
  \par\vskip 0.5em\relax
}

\newcommand{\qayak}{\textsf{\textsl{Qayak}}\xspace}

\definecolor{cuedescbg}{gray}{0.90}

\newcommand{\chip}[2]{%
  \tikz[baseline=(chip.base)]{%
    \node[
      fill=#1,
      text=white,
      rounded corners=1.5pt,
      inner xsep=3pt,
      inner ysep=3pt,
      font=\sffamily\bfseries\footnotesize
    ] (chip) {#2};
  }%
  \hspace{0.15em}%
}

\definecolor{c1blue}{rgb}{0.000,0.447,0.698}   %
\definecolor{c2green}{rgb}{0.000,0.420,0.310}  %
\definecolor{c3orange}{rgb}{0.761,0.333,0.000} %

\newcommand{\COne}{\chip{c1blue}{C1}}
\newcommand{\CTwo}{\chip{c2green}{C2}}
\newcommand{\CThree}{\chip{c3orange}{C3}}

\newcommand{\cuedesc}[1]{%
  {%
    \setlength{\fboxsep}{4pt}%
    \colorbox{cuedescbg}{%
      \parbox[t]{%
        \dimexpr\linewidth-2\fboxsep\relax
      }{%
        \small
        \raggedright
        #1\par
      }%
    }%
  }%
}

\usepackage{xcolor} 

\usepackage{tikz}

\definecolor{QayakA}{HTML}{007AC6}
\definecolor{QayakB}{HTML}{A600B1}
\definecolor{QayakC}{HTML}{031196}
\definecolor{QayakD}{HTML}{E87020}

\begin{document}

\title[\qayak]{Reading Between the Lines: Enriching Transcripts with Audiovisual Cues for Think-Aloud Analysis}

\author{Run Huang}
\orcid{0000-0000-0000-0000}
\affiliation{%
  \institution{University of Southern California}
  \city{Los Angeles}
  \state{California}
  \country{United States}
}
\email{runhuang@usc.edu}

\author{Anna Katherine Zhao}
\orcid{0000-0000-0000-0000}
\affiliation{%
  \institution{University of Southern California}
  \city{Los Angeles}
  \state{California}
  \country{United States}
}
\email{annaazhao@gmail.com}

\author{Sujay Maladi}
\orcid{0000-0000-0000-0000}
\affiliation{%
  \institution{University of Southern California}
  \city{Los Angeles}
  \state{California}
  \country{United States}
}
\email{maladi@usc.edu}

\author{Angel Hsing-Chi Hwang}
\orcid{0000-0000-0000-0000}
\affiliation{%
  \institution{University of Southern California}
  \city{Los Angeles}
  \state{California}
  \country{United States}
}
\email{angel.hwang@usc.edu}

\author{Souti Chattopadhyay}
\orcid{0000-0000-0000-0000}
\affiliation{%
  \institution{University of Southern California}
  \city{Los Angeles}
  \state{California}
  \country{United States}
}
\email{schattop@usc.edu}

\renewcommand{\shortauthors}{Huang et al.}
\newcommand{\inlinequote}[1]{{``\textit{#1}''}}

\begin{abstract}
Think-aloud recordings capture rich audiovisual context but are inefficient to analyze; transcripts streamline analysis yet strip away much of that context. To combine their complementary strengths, we explore encoding audiovisual information visually within the transcript. Interviews with eight experts in qualitative analysis and a survey of 36 researchers informed which audiovisual signals to encode and how. Building on these findings, we developed \qayak, a usability analysis tool that conveys vocal delivery and pacing through inline typography and summarizes onscreen activity in a synchronized user journey. A within-subjects usability study (N=14) found that \qayak helped researchers recognize noteworthy moments during initial analysis, retrieve relevant evidence when revisiting recordings, and reconstruct context across time and modalities. The cues guided researchers' attention without dictating their judgment. Our findings illustrate how computational tools can support qualitative analysis by making audiovisual evidence easier to notice, examine, and revisit while leaving interpretation to researchers.
\end{abstract}

\ccsdesc[500]{Human-centered computing~Interactive systems and tools}

\keywords{Qualitative Analysis, Think-Aloud, Usability Evaluation}

\begin{teaserfigure}
  \centering
  \includegraphics[width=0.95\textwidth]{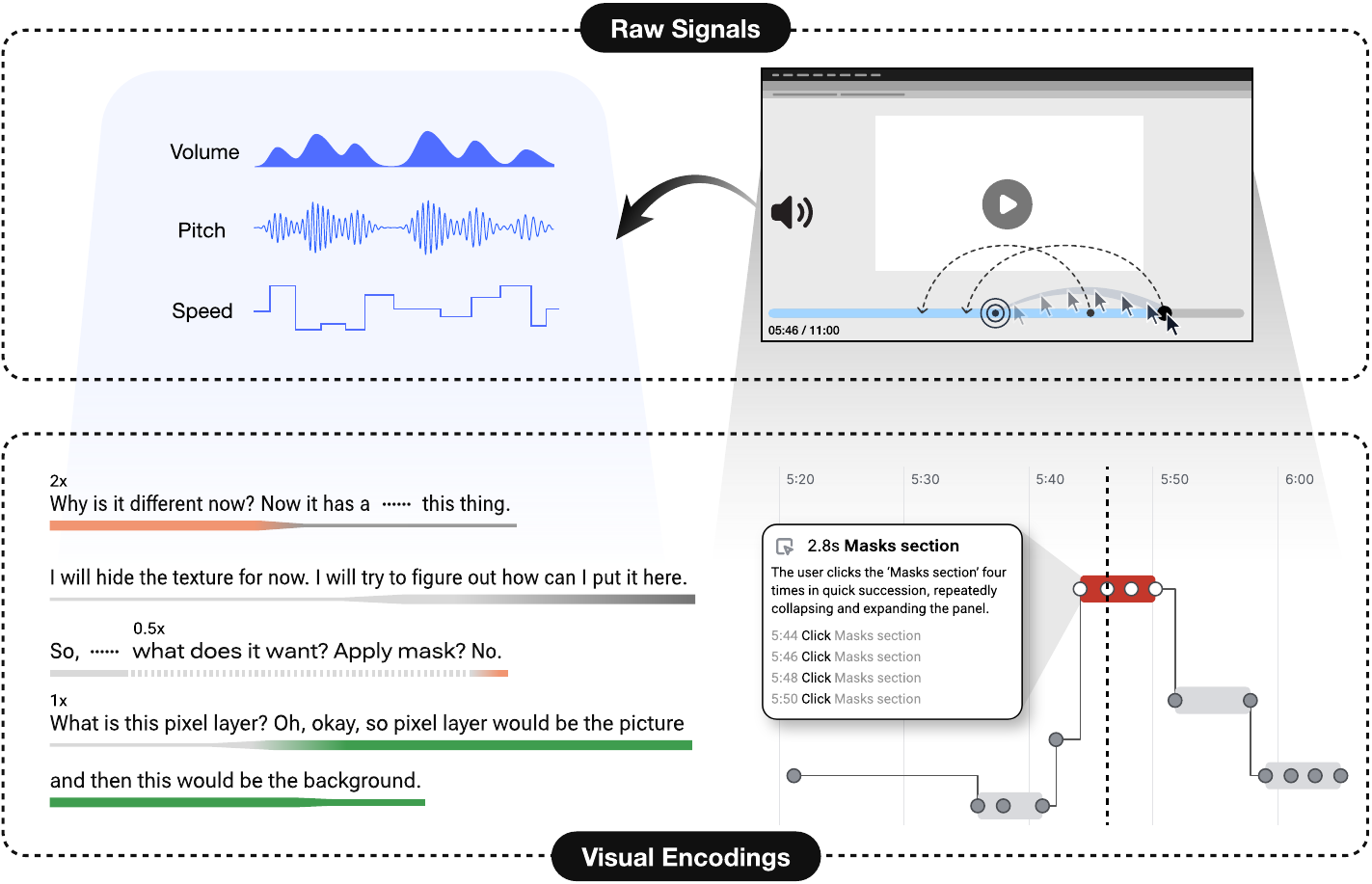}
  \caption{\textbf{From raw audiovisual signals to cues researchers can read.}
  A think-aloud recording carries low-level signals such as volume, pitch, and speech rate, along with the timing and sequence of onscreen actions (top). Rather than showing these signals directly, \qayak distills them into visual encodings within the researcher's primary analytic materials (bottom). Vocal delivery, speech rate, and pauses appear inline in the transcript, while onscreen actions and behavioral patterns, such as four rapid clicks on the same panel, are summarized in a coordinated user journey. Each cue stays linked to the moment it describes, so researchers can check it against the recording.}
  \Description{Two panels. The top panel shows raw signals from a think-aloud recording: waveforms for volume, pitch, and speech rate beside a video player. The bottom panel shows the same moments as Qayak presents them: transcript sentences with colored underlines, speech-rate labels such as 2x and 0.5x, and dotted pause marks, next to a timeline of onscreen actions in which a highlighted span describes the user clicking the Masks section four times in quick succession.}
  \label{fig:teaser}
\end{teaserfigure}

\maketitle

\section{Introduction}
Qualitative researchers seek to understand people's experiences and underlying mental states~\cite{subramanian2021detectables, Wright2008EmpathyAE,Rietz2021CodyAA}. This requires attending not only to what participants say, but also to the nonverbal context~\cite{craig2021engaging,Fan2021OlderAT}. Vocal delivery, pacing, and behavioral patterns all shape how their words are interpreted. Think-aloud screen recordings are widely used to capture such multimodal evidence~\cite{fan2020vista,soure2022coux}, preserving participants' words alongside how they speak and what they do on screen. Yet these recordings are difficult to work with: unlike text, audio and video unfold linearly and cannot be easily skimmed or searched~\cite{fouse2011chronoviz,Fraser2019RePlayCP}. This limitation is compounded by the exploratory and nonlinear nature of qualitative analysis~\cite{jiang2021serendipity,subramanian2021detectables}. As new patterns and hypotheses emerge, researchers often need to revisit specific moments in earlier data to iteratively refine their codes and interpretations. When working directly from the recordings, each revisit often means scrubbing through or rewatching long stretches of footage.

To reduce this burden, many researchers instead work primarily from transcripts, which are easier to navigate, code, compare, and synthesize~\cite{subramanian2021detectables}. However, transcripts strip away much of the nonverbal context that shapes interpretation. For example, a seemingly positive remark like ``oh, that's helpful'' may convey dissatisfaction when delivered sarcastically~\cite{fan2019verbalizations}, while a silent stretch of repeated attempts leaves no trace in the transcript at all. Without such context, researchers risk overlooking evidence or even misinterpreting a moment~\cite{subramanian2021detectables}. This points to a tension between efficiency and fidelity: transcripts are easy to navigate and synthesize but lose crucial audiovisual context, while recordings preserve it but are costly to work with.

Prior work in usability analysis suggests that visualizing audiovisual signals can help ease this tension. Systems like VisTA~\cite{fan2020vista} and CoUX~\cite{soure2022coux} expose auditory features, while uxSense~\cite{batch2024uxsense} surfaces behavioral signals to help analysts locate usability issues. However, these systems place audiovisual information in separate timelines or feature panels alongside the transcript and video. While such views provide an overview for locating salient regions, they offer limited support when researchers read the transcript closely to interpret and code specific moments~\cite{fan2020vista}. Moreover, existing systems often display isolated, low-level acoustic measures like pitch and intensity, forcing researchers to mentally piece them together to reconstruct how an utterance was delivered. These limitations point to a design opportunity: can we distill raw audiovisual signals into legible visual cues that become part of how the transcript itself is read, while leaving interpretation to researchers?

To explore this design space, we conducted a formative study with eight expert qualitative researchers. The study revealed three recurring challenges: \COne \textit{prospectively} noticing moments that warrant closer attention, \CTwo \textit{retrospectively} locating relevant moments as new questions and hypotheses emerge, and \CThree reconstructing the \textit{temporal} and \textit{cross-modal} context needed to interpret them. To navigate these challenges, experts drew on audiovisual signals such as vocal delivery and interaction patterns. However, the usefulness and interpretation of these signals depended heavily on the context and goals of each study. For example, some experts found vocal delivery relevant in \textit{evaluative} user studies but less so in \textit{exploratory} interviews. To ground our design and evaluation in a specific analytic setting, we follow prior work~\cite{fan2020vista,soure2022coux,batch2024uxsense} and focus on screen-based think-aloud studies in UX research. Within this setting, we synthesized the audiovisual signals experts found useful into a taxonomy. Finally, we surveyed 36 qualitative researchers on how auditory signals could be visually encoded within transcripts so that vocal delivery and pacing are immediately perceptible without disrupting reading.

Building on these findings, we developed \qayak, a usability analysis tool that enriches transcripts with audiovisual cues to help researchers notice, locate, and contextualize moments of interest. \qayak encodes paralinguistic cues like vocal energy and tone through inline typography, while conveying temporal cues such as speech rate and pauses through font width and spacing. Alongside the transcript, a synchronized user journey maps onscreen actions around the current playback position, tracing how the user moves between interface elements and highlighting patterns such as repetition, reversal, and abandonment. By translating audiovisual evidence into visual representations, \qayak makes speech delivery, pacing, and visual context skimmable much like text, allowing researchers to scan, examine, and revisit relevant moments without constant scrubbing or replay. Moreover, \qayak surfaces observable audiovisual signals without prescribing how they should be interpreted. For example, it shows that a user's tone turned negative and less assertive, but leaves it to researchers to decide whether that reflects confusion, frustration, or active exploration.

We evaluated \qayak in a within-subjects study where 14 researchers analyzed two think-aloud recordings of novice software users. Participants first coded friction moments where a user struggled, then revisited the recordings to locate moments of realization when the user figured something out, and finally inductively coded how those realizations occurred. Compared with an otherwise identical baseline without audiovisual cues, \qayak helped participants identify and correctly code more friction moments during initial review, and retrieve substantially more realizations when revisiting. It also made context easier to reconstruct: participants reported understanding moments more easily without replaying the video, although the quality of their open codes did not differ significantly. Interaction traces showed that participants navigated more actively and watched more selectively with \qayak. These cues guided attention without replacing researcher judgment: participants still checked the video before coding, did not blindly follow highlighted passages, and did not overlook unmarked parts of the transcript.

More broadly, \qayak invites us to rethink the role of AI in qualitative analysis. Rather than proposing interpretations, AI can make the underlying evidence easier to access and leave interpretation to the researcher.

\section{Related Work}
\label{sec:related-work}

\subsection{Working with Think-Aloud Recordings}
\label{sec:rw-recorded-experiences}
The think-aloud protocol is widely used in usability evaluation~\cite{borenthinkingaloud,McDonaldexploring}. It asks participants to verbalize their thoughts while performing tasks, providing rich data about their experiences and cognitive processes~\cite{ericsson1993protocol}. However, analyzing the resulting audiovisual recordings is time-consuming. Unlike text, audio and video unfold linearly, making them difficult to skim or search~\cite{arons1997speechskimmer,videodigests}. Researchers therefore often rely on transcripts for much of their analysis. A 2021 survey found that 60\% of respondents worked primarily from transcripts and consulted recordings only for clarification, while another 13\% relied solely on transcripts~\cite{subramanian2021detectables}. Yet transcripts omit much of the nonverbal context, which can lead researchers to overlook important evidence or misinterpret participants' experiences~\cite{crichton2005clipping,mclellan2003constraints}. For example, Craig et al. found that video analysis revealed discrepancies between speech and body language that transcript-based analysis missed~\cite{craig2021engaging}.

To support direct analysis of recordings, tools such as ELAN~\cite{wittenburg2006elan} and Transana~\cite{Woods2011Tales} synchronize video with transcripts, allowing researchers to annotate speech, gestures, and other behaviors. General-purpose QDA tools such as MAXQDA, ATLAS.ti, and NVivo display audio waveforms, and some conversation analysts use Praat~\cite{boersma2001praat} to plot pitch and intensity traces alongside transcripts~\cite{walker2017visual}. However, finding noteworthy moments still requires substantial manual effort: annotations capture only what researchers have already noticed, and waveforms or acoustic traces must be inspected closely to identify salient events.

To reduce this effort, researchers have explored automatically detecting noteworthy moments through vocal and behavioral signals, such as unusual speech patterns~\cite{fan2019verbalizations} and backtracking actions like undo and erase~\cite{akers2012backtracking}. VisTA~\cite{fan2020vista} visualizes speech features on separate timelines and uses them to predict usability issues. CoUX~\cite{soure2022coux} incorporates visual cues and supports collaborative annotation, while uxSense~\cite{batch2024uxsense} extracts a broader range of behavioral signals, including posture, head pose, and facial expressions.

These systems work well for scanning a session to locate salient regions~\cite{fan2020vista}, but offer limited support for closely examining a particular moment. Signals appear on separate timelines or feature panels detached from the transcript, so researchers must switch between views and hold details in memory~\cite{baldonado2000guidelines,huang2025beyond}. Moreover, tools like VisTA and CoUX expose individual low-level measures such as pitch and speech rate, which are ambiguous without context. Raised pitch, for example, can accompany anger, fear, or joy~\cite{scherer2003vocal}, and isolated actions reveal little about the task a user was pursuing or the difficulty they encountered~\cite{hilbert2000extracting}. Researchers must therefore piece together scattered signals to understand how an interaction unfolded. \qayak addresses this gap by embedding perceptual cues of vocal delivery directly in the transcript and presenting a coordinated summary of onscreen activity, so researchers can examine what was said, how it was said, and what happened onscreen together, without reconstructing the context from separate streams of low-level signals.

\subsection{Encoding Vocal Delivery Inline with Text}
\label{sec:rw-visual-representations}
To keep vocal delivery anchored to spoken words, conversation analysis uses Jeffersonian notation, which marks pauses, elongation, and shifts in pitch, volume, or tempo inline through typographic symbols~\cite{jefferson2004glossary}. Extending this approach beyond speech, Harper et al. developed a notation system for both vocal and bodily expressions, showing that such details can enrich or even contradict the spoken words~\cite{harper2026enhancing}. However, producing these notations requires substantial manual effort~\cite{umair2022gailbot,harper2026enhancing}, so researchers typically apply them only to selected excerpts rather than entire recordings~\cite{halpin2021using}. They also rely on specialized conventions that are difficult to interpret without training, limiting adoption beyond the research communities that developed them~\cite{park2022jeffersonian,goodman2017conduct,kim2023empirical}.

Visual encodings offer an alternative to symbolic notation for conveying vocal expression in text. Kinetic typography animates text to express emotion and direct attention~\cite{lee2002engine,wakeywakey}, while speech-modulated typography maps acoustic features such as pitch and loudness onto typographic attributes~\cite{pataca2023hidden}. Similarly, research on accessible captions has explored typographic styling to convey prosody and emotion to Deaf and hard-of-hearing viewers~\cite{pataca2023prosody,kim2023visible,pataca2024caption}. Yet these studies highlight a tradeoff between expressiveness and readability: cues prominent enough to signal vocal nuance risk distracting readers from the words themselves. \qayak combines the Jeffersonian principle of anchoring vocal delivery to spoken words with the more intuitive visual language of typography, using automatically extracted cues in a transcript designed to stay readable.

\subsection{Roles of AI in Qualitative Analysis}
\label{sec:rw-agency}
AI assistance for qualitative analysis differs in how much interpretation it takes on. Some systems extend researchers' own interpretations: Cody~\cite{Rietz2021CodyAA} and PaTAT~\cite{gebreegziabher2023patat} learn from existing codes to suggest labels through explainable, editable rules, an approach researchers have welcomed~\cite{marathe2018semiautomated}. LLM-based systems instead propose interpretations directly, inducing concepts~\cite{lam2024lloom}, suggesting codes and themes~\cite{gao2024collabcoder,ye2025scholarmate}, or identifying and summarizing potential usability problems~\cite{kuang2024enhancing,kuang2026buddy,turbeville2024llm}. A third line of work directs researchers' attention without proposing interpretations. Chen et al. highlight ambiguous or inconsistently coded text~\cite{chen2018ambiguity}, Reflexis supports collaborative deliberation without recommending codes~\cite{ye2026reflexis}, and Subramanian et al. propose automating the identification of \textit{detectables}, perceptible cues that point to segments worth inspecting, while leaving interpretation to researchers~\cite{subramanian2021detectables}. \qayak follows this direction, surfacing vocal and behavioral cues alongside the original recording without suggesting what they mean, though their presentation can still shape where researchers look.

\begin{table*}[t]
\small
\caption{Demographics and analysis practices of the expert participants in the formative study.}
\label{tab:experts}
\setlength{\tabcolsep}{4pt}
\newcommand{\gmain}{$\bullet$}   %
\newcommand{\galso}{$\circ$}     %
\newcommand{\tused}{\checkmark}  %
\newcolumntype{M}{>{\centering\arraybackslash}p{0.86cm}} %
\begin{tabularx}{\textwidth}{@{}l l l c @{\hskip 8pt} M@{}M@{}M @{\hskip 8pt} M@{}M@{}M @{\hskip 8pt} >{\raggedright\arraybackslash}X@{}}
\toprule
 & & & & \multicolumn{3}{c}{Type of Analysis} & \multicolumn{3}{c}{TA Approaches~\cite{braun2022conceptual}} & \\
\cmidrule(r{8pt}){5-7} \cmidrule(r{8pt}){8-10}
ID & Position & Research Area & YoE & Expl. & Eval. & Theo. & Refl. & Code. & Reli. & Software \\
\midrule
F1 & Asst. Professor & Software Engineering & 10+   & \gmain & \galso &        & \tused &   \tused     & \tused & MAXQDA, Excel \\
F2 & UX Researcher   & UX Research          & 3--5  & \galso & \gmain &        &    \tused    &        & \tused & Maze, Spreadsheet \\
F3 & PhD Student     & HCI                  & 3--5  & \gmain & \galso &        &        &        & \tused & Spreadsheet \\
F4 & Asst. Professor & Communication, HCI   & 5--10 & \gmain & \gmain &        &        & \tused & & Miro \\
F5 & PhD Student     & Software Engineering & 3--5  & \gmain &        & \galso &        &        & \tused & Dedoose \\
F6 & PhD Student     & CS Education         & 3--5  & \gmain & \galso & \galso &        & \tused &        & ELAN \\
F7 & PhD Student     & HCI                  & 3--5  & \gmain & \galso &        &        &   \tused     & \tused & Label Studio \\
F8 & Asst. Professor & HCI                  & 10+   & \gmain & \gmain & \galso & \tused &        & \tused & ATLAS.ti \\
\bottomrule
\end{tabularx}

\vspace{2pt}
\raggedright\footnotesize
\textbf{YoE:} years of experience with qualitative analysis. 
\textbf{Study Type} ($\bullet$ = primary, $\circ$ = secondary): exploratory (Expl.), evaluative (Eval.), or theory-building (Theo.). 
\textbf{Thematic Analysis:} reflexive (Refl.), codebook (Code.), or coding reliability (Reli.). 
All experts primarily use thematic analysis; F2 and F5 also use affinity mapping and grounded theory, respectively.
\end{table*}

\section{Formative Study}
Prior work has shown that certain vocal~\cite{fan2019verbalizations} and behavioral signals~\cite{batch2024uxsense} can support UX evaluation. Yet these studies examined only a small set of features selected a priori. More broadly, it remains unclear what audiovisual signals qualitative researchers naturally attend to and how these signals inform their analysis. To characterize this space, we conducted a formative study with experts in qualitative analysis. We synthesized our findings into a taxonomy of meaningful signals and derived design goals for representing them as analytic cues in \qayak.

\subsection{Expert Interviews}
\subsubsection{Participants} We recruited eight experts in qualitative analysis (F1--F8; Table~\ref{tab:experts}) with at least three years of experience, including three assistant professors, four senior doctoral students, and one industry UX researcher. Their research spans HCI, empirical software engineering, CS education, and communication. All eight conducted \textit{exploratory} studies to understand people's experiences and practices, with seven identifying this as a primary goal ($\bullet$). Seven also conducted \textit{evaluative} studies to assess systems or designs, and three pursue \textit{theory-building} work to develop conceptual frameworks.

\subsubsection{Procedure} 
Each semi-structured interview lasted 45--60 minutes and was recorded and transcribed. After discussing their research backgrounds, experts walked us through their typical workflows for analyzing audiovisual data, from receiving raw recordings to developing findings. We then asked how they identify moments that warrant closer attention and what strategies they use to locate specific points of interest. Finally, experts interacted with a design probe that embedded sample auditory and behavioral signals into the transcript of a think-aloud screen recording (Appendix~\ref{app:probe}). We asked them to reflect on the usefulness of the presented signals and envision others that could also support their analysis.

\subsubsection{Analysis} 
We analyzed the interview transcripts using applied thematic analysis~\cite{guest2012applied}. Two authors collaboratively coded one session to build an initial codebook and independently coded a second to assess agreement (Cohen's $\kappa= 0.7312$). After resolving disagreements, they split the remaining six sessions to code individually and then met to consolidate emerging codes into a final codebook. Based on the workflows experts described, one author classified their practices into the three traditions of thematic analysis defined by Braun and Clarke~\cite{braun2022conceptual}: \textit{reflexive}, which develops codes and themes interpretively and treats researcher subjectivity as a resource; \textit{codebook}, which uses a structured codebook to guide analysis without measuring agreement; and \textit{coding reliability}, which emphasizes coding consistency across multiple coders and calculates inter-coder agreement. Finally, to construct a taxonomy, one author organized the codes describing signals that experts attend to by modality (vocal, temporal, and visual) and type (e.g., vocal energy, speech pauses). For each signal, they cataloged its observable forms (e.g., a sudden rise or drop) and the analytic meanings experts associated with them (e.g., struggle or uncertainty). The second coder reviewed this taxonomy, and the two refined it through discussion.

\begin{figure*}[t]
    \centering
    \includegraphics[width=\textwidth]{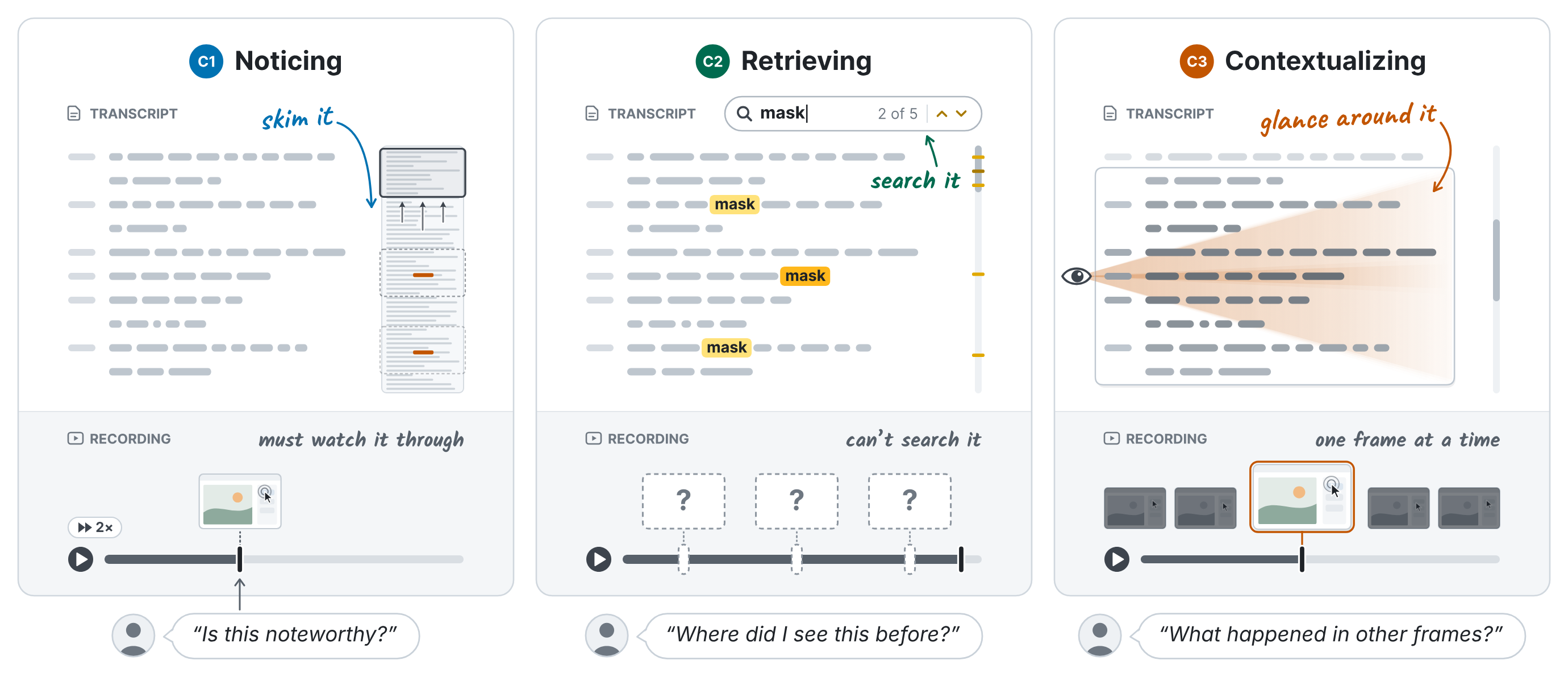}
    \caption{\textbf{Three challenges in analyzing audiovisual recordings.} Transcripts can be skimmed, searched, and read with their surrounding lines in view, whereas recordings unfold linearly. (C1) Even at $2\times$ speed, researchers must watch a recording through to notice noteworthy moments, such as the one at the playhead; (C2) they cannot search it to find a moment they saw earlier; and (C3) they see only one frame at a time, without the surrounding visual context needed to interpret it.}
    \Description{Three side-by-side panels each compare a transcript with a recording timeline. In the first panel, C1 Noticing, the transcript can be skimmed at a glance with a minimap, while the recording must be watched through, here at double speed. A researcher asks about the frame at the playhead, ``Is this noteworthy?'' In the second panel, C2 Retrieving, a keyword search highlights matches in the transcript, while the recording, already watched almost to the end, cannot be searched. A researcher asks, ``Where did I see this before?'' In the third panel, C3 Contextualizing, the surrounding transcript lines are visible together, while the recording shows one frame at a time. A researcher asks, ``What happened in other frames?''}
    \label{fig:workflow}
\end{figure*}

\subsection{Challenges in Analyzing Audiovisual Data}
\label{sec:challenge}
Qualitative analysis is typically exploratory and iterative: researchers read through the data to gain an overall sense of it, develop preliminary codes and interpretations, and then revisit earlier material as their understanding evolves or new questions emerge~\cite{saldana2021coding,braun2006using,glaser1967discovery}. All experts in our interviews described this nonlinear process, but highlighted a fundamental tension with the linear nature of audiovisual recordings. Unlike text, which is laid out spatially and can be scanned at a glance, audio and video unfold over time and must be consumed sequentially, making it harder to notice, relocate, and contextualize relevant moments. This led to three recurring challenges.

\textit{\COne Recognizing noteworthy moments during linear playback.}
Researchers typically approach their data without knowing what will prove analytically important~\cite{subramanian2021detectables}. With transcripts, experts could \inlinequote{just skim read} to build a \inlinequote{mental model of how the session went} [F8]. This overview helped them judge \inlinequote{what looks interesting, what doesn't} [F1] and \inlinequote{learn what pattern[s] or phenomen[a] to look for} [F5]. Recordings offered no comparable overview: \inlinequote{there's no skimming concept in video} [F3]. Experts instead \inlinequote{[had] to watch it sequentially} [F1], deciding on the fly which moments were worth annotating or coding. Without an overview to guide their focus, they felt they \inlinequote{should be paying attention to pretty much everything that's happening} [F6], which was mentally taxing and could cause \inlinequote{sensory overload} [F1]. As playback continued, noteworthy moments outside their immediate focus could pass unnoticed [F2,3,4,8].

\textit{\CTwo Retrieving relevant moments in an unsearchable medium.}
Qualitative analysis rarely proceeds in a single pass~\cite{saldana2021coding}. As their understanding evolves, researchers repeatedly return to earlier data to refine their codes~\cite{saldana2021coding,glaser1965constant}, test emerging hypotheses against the evidence~\cite{corbin1990grounded}, and triangulate their findings~\cite{patton1999enhancing}. In such cases, experts knew what they wanted to find but had no \inlinequote{systematic} [F4] or \inlinequote{smart ways} [F7] to locate it in recordings. As F8 explained, \inlinequote{it's hard for me to remember which of the previous participants would have this behavior, because I was not looking for that behavior}, which could mean having to \inlinequote{redo the whole thing, starting with participant one all over again}. With transcripts, researchers could at least search for keywords to find relevant excerpts, whereas onscreen events and unverbalized behaviors in recordings could not be searched at all. When a behavior was tied to a recognizable task or screen, experts could sometimes spot it while fast-forwarding; otherwise, as F8 put it, finding it \inlinequote{just requires you to watch the entire video}, usually \inlinequote{from start to end} [F4]. Since each revisit often meant rewatching, experts found this iterative process particularly \inlinequote{tedious} [F5,8] and \inlinequote{painful} [F1,7,8] with recordings.

\textit{\CThree Reconstructing context across modalities and time.} To interpret a moment accurately, researchers draw on both its temporal context and evidence across multiple modalities~\cite{subramanian2021detectables,craig2021engaging}. Yet audiovisual data makes it hard to keep track of either. While transcripts keep surrounding lines visible, videos show only the current frame. Researchers have to scrub through earlier footage just to trace what led up to an event. F8 described having to \inlinequote{repeatedly go back and look at what were the previous events to code something correctly}, turning \inlinequote{coding 5 minutes of video} into \inlinequote{watching 25 minutes of the video}. Meanwhile, meaningful evidence unfolds simultaneously across spoken words, vocal delivery, and visual actions. Researchers therefore have to attend to all these channels at once while keeping earlier details in memory as playback moves on. F8 found it \inlinequote{very tedious to watch, listen, and remember the context of what's going on, all at the same time}. To preserve this context for later analysis, experts like F1 wrote memos~\cite{birks2008memoing}. Even so, as F8 noted, \inlinequote{your notes don't always capture the rationale}, so researchers still had to \inlinequote{replay parts of the video again and again}.

\subsection{A Taxonomy of Audiovisual Signals}
As experts described how they navigated and interpreted recordings, all eight naturally brought up audiovisual signals they attended to during analysis. We organized these signals into vocal, temporal, and visual categories based on their observable forms. Experts drew on them to locate potentially relevant moments, reconstruct their surrounding context, and inform their interpretation. Table~\ref{tab:taxonomy} summarizes the signals, their observable forms, and the functions and possible meanings experts associated with them.

\begin{table*}[t]
\centering
\small
\setlength{\tabcolsep}{2pt}
\renewcommand{\arraystretch}{1.0}
\newcommand{\taxsrc}[1]{\nobreak\hspace{0.1em}\textsubscript{\scriptsize #1}}
\newcommand{\taxmark}{\raisebox{-0.1ex}{\scalebox{1.65}{\textbullet}}}
\newcommand{\avhigh}{\ensuremath{+}}
\newcommand{\avlow}{\ensuremath{-}}
\newcommand{\avrise}{\ensuremath{\uparrow}}
\newcommand{\avdrop}{\ensuremath{\downarrow}}
\newcommand{\avchange}{\ensuremath{\Delta}}
\newcommand{\avrepeat}{\ensuremath{\times n}}
\newcommand{\avdeviate}{\ensuremath{\neq}}
\newcommand{\taxfamily}[2]{%
  \multicolumn{6}{@{}l@{}}{\colorbox{black!7}{%
    \parbox{\dimexpr\textwidth-2\fboxsep\relax}{%
      \rule[-0.6ex]{0pt}{2.8ex}\textbf{\makebox[1.7em][l]{#1}#2}}}}\\[2pt]}
\caption{\textbf{Taxonomy of audiovisual signals identified in the formative study.} Signals are grouped into vocal, temporal, and visual categories, with their observable forms, analytic functions, and possible uses. \textbf{Functions:} L = Locate; C = Contextualize; I = Interpret. \textbf{Markers:} $(+)$ above threshold; $(-)$ below threshold; $(\uparrow)$ sudden rise; $(\downarrow)$ sudden drop; $(\Delta)$ notable event or change; $(\times n)$ repetition; $(\neq)$ deviation from an expected pattern.}
\label{tab:taxonomy}
\ifdefined\Description
\Description{A hierarchical taxonomy with three signal families: vocal, temporal, and visual. Seven signal dimensions contain sixteen observable cues, with the original manifestation icons beside their descriptions. A three-column dot matrix identifies whether each manifestation helps locate, contextualize, or interpret a moment. Possible analytic uses retain their supporting expert identifiers.}
\fi
\begin{tabularx}{\textwidth}{@{}
  >{\raggedright\arraybackslash}p{0.13\textwidth}
  >{\raggedright\arraybackslash}X|
  >{\centering\arraybackslash}p{0.022\textwidth}
  >{\centering\arraybackslash}p{0.022\textwidth}
  >{\centering\arraybackslash}p{0.022\textwidth}|@{\hspace{6pt}}
  >{\fontsize{8pt}{11pt}\selectfont\raggedright\arraybackslash}p{0.30\textwidth}@{}}
\toprule
\multirow{2}{*}{\textbf{Signals}} & \multirow{2}{*}{\textbf{Observable}} &
\multicolumn{3}{c|@{\hspace{6pt}}}{\textbf{Function}} &
\multirow{2}{*}{\small\textbf{Possible analytic use}} \\
\cmidrule(lr){3-5}
& &
\textbf{L} & \textbf{C} & \textbf{I} & \\
\taxfamily{I}{Vocal signals}
\textbf{Tone} & $(\avhigh)$ Positive or upbeat tone &
\taxmark & & \taxmark & Excitement\taxsrc{F4} \\
\addlinespace[3pt]
& $(\avlow)$ Negative, subdued, or hesitant tone &
\taxmark & & \taxmark & Struggle\taxsrc{F3,6}\newline Uncertainty\taxsrc{F6} \\
\addlinespace[3pt]
& $(\avchange)$ Shift in intonation or emphasis &
& & \taxmark & Speaker intent\taxsrc{F6} \\
\cmidrule(lr){1-6}
\textbf{Vocal energy} & $(\avrise)$ Sudden rise in energy or intensity &
\taxmark & & \taxmark & Excitement\taxsrc{F3,4} \\
\addlinespace[3pt]
& $(\avlow)$ Sustained quiet or low-energy delivery &
\taxmark & & \taxmark & Struggle\taxsrc{F8}\newline Uncertainty\taxsrc{F8} \\
\cmidrule(lr){1-6}
\textbf{Speech rate} & $(\avdrop)$ Noticeable slowdown from preceding speech &
\taxmark & & \taxmark & Uncertainty\taxsrc{F2,6,8}\newline Deliberation\taxsrc{F2,6} \\
\taxfamily{II}{Temporal signals}
\textbf{Speech pauses} & $(\avhigh)$ Prolonged silence beyond the expected duration &
\taxmark & & & Struggle\taxsrc{F2,5}\newline Deliberation\taxsrc{F3,5,7}\newline Unspoken activity\taxsrc{F1,3} \\
\addlinespace[3pt]
& $(\avchange)$ Unexpected break in otherwise continuous speech &
\taxmark & & & Uncertainty\taxsrc{F2,5} \\
\cmidrule(lr){1-6}
\textbf{Inactivity} & $(\avhigh)$ Extended period with little or no visible input &
\taxmark & & & Struggle\taxsrc{F7}\newline Deliberation\taxsrc{F4}\newline Reading\taxsrc{F6} \\
\addlinespace[3pt]
& $(\avchange)$ Abrupt stop in typing or cursor movement &
\taxmark & & & Deliberation\taxsrc{F4} \\
\addlinespace[3pt]
\taxfamily{III}{Visual signals}
\textbf{Interface context} & Cursor position and movements &
& \taxmark & & Referenced UI object\taxsrc{F2,6,8} \\
\addlinespace[3pt]
& Action on a task-relevant UI element &
\taxmark & & & Target behavior\taxsrc{F2,3,4,5,6,8} \\
\addlinespace[3pt]
& $(\avchange)$ Current screen, interface state, or recent actions &
& \taxmark & & Task stage\taxsrc{F1,2,6,8} \\
\cmidrule(lr){1-6}
\textbf{Interaction patterns} & $(\avrepeat)$ Repeated action or retry loop &
\taxmark & & \taxmark & Fixation\taxsrc{F3}\newline Getting stuck\taxsrc{F5} \\
\addlinespace[3pt]
& $(\avchange)$ Switch between tools or approaches &
\taxmark & & \taxmark & Strategy change\taxsrc{F5,6} \\
\addlinespace[3pt]
& $(\avdeviate)$ Departure from expected action sequence &
\taxmark & & \taxmark & Journey deviation\taxsrc{F2,4,8} \\
\bottomrule
\end{tabularx}
\end{table*}

\subsubsection{Vocal Signals}
Vocal signals captured how the spoken words were delivered, e.g., how energized or positive a speaker sounds. Four experts attended to tone and vocal energy, particularly when a speaker's delivery became unusually intense, subdued, or changed abruptly. F3 and F4, for instance, expected pitch or volume to rise in \inlinequote{aha moments}, whereas F8 saw low-energy speech as a possible sign of \inlinequote{confusion, struggle points}. Experts also relied on vocal delivery to interpret the meaning of an utterance. F6 described tone as \inlinequote{very telling} because the same words could convey different intentions depending on how they were spoken. 

\subsubsection{Temporal Signals}
Temporal signals marked breaks and shifts in the flow of speech and onscreen activity. Across all eight interviews, experts noted that participants often \inlinequote{failed to verbalize their thoughts} [F8] when they were confused, struggling, or actively thinking. Yet these were precisely the cognitive states researchers sought to understand. Some experts, therefore, had to manually annotate the transcript to reconstruct its temporal structure. For instance, F3 would insert empty rows to mark silent periods, while F6 added ellipses to indicate trailing off or interruptions.

Three experts also attended to changes in speaking speed, linking slower speech to confusion or uncertainty: a participant might be \inlinequote{pivoting to something else} [F6] or still \inlinequote{trying to formulate} their thoughts [F2], and F8 noted that confused participants spoke \inlinequote{much slower}. Nevertheless, experts mainly treated these changes as landmarks for noteworthy moments rather than direct evidence of emotional states, because their meaning \inlinequote{can be interpreted a lot of different ways} [F6] depending on context.

\begin{figure*}[t]
  \centering

  \captionsetup[subfigure]{
    font=small,
    justification=raggedright,
    singlelinecheck=false,
    labelfont=bf,
    skip=2pt
  }

  \setlength{\tabcolsep}{0pt}

  \begin{tabularx}{\textwidth}{
    @{}
    >{\centering\arraybackslash}X
    @{\hspace{5mm}}
    >{\centering\arraybackslash}X
    @{}
  }
    \textbf{Explicit design}
    &
    \textbf{Implicit design}
  \end{tabularx}

  \vspace{2mm}

  \begin{subfigure}[t]{\textwidth}
    \caption{\textbf{Vocal energy}}
    \label{figdesignenergy}

    \begin{tabularx}{\textwidth}{
      @{}
      >{\raggedright\arraybackslash}X
      @{\hspace{5mm}}
      >{\raggedright\arraybackslash}X
      @{}
    }

      \includegraphics[width=\linewidth]{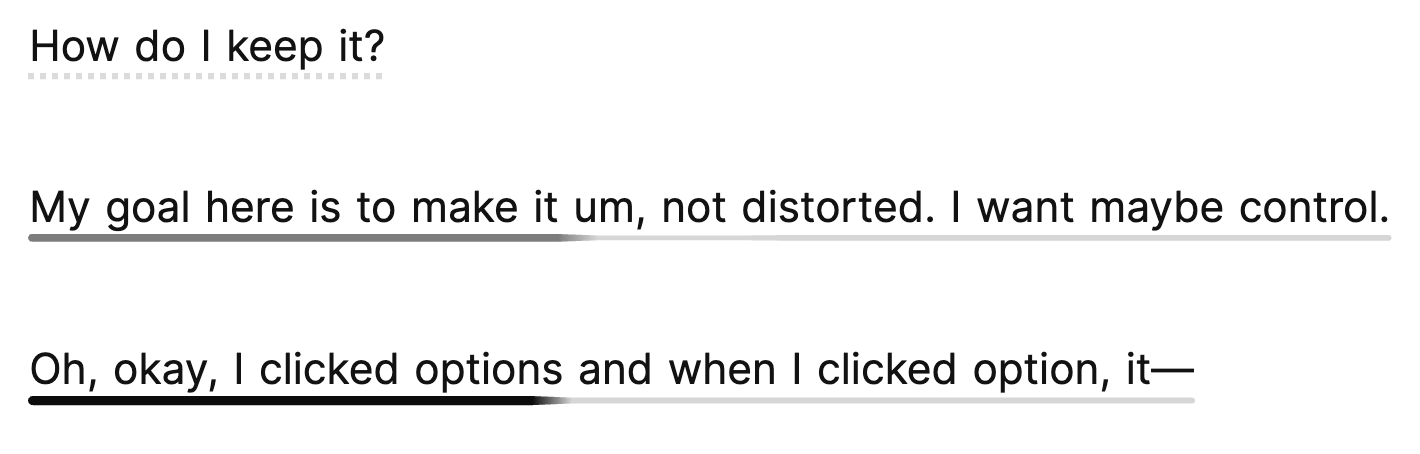}
      &
      \includegraphics[width=\linewidth]{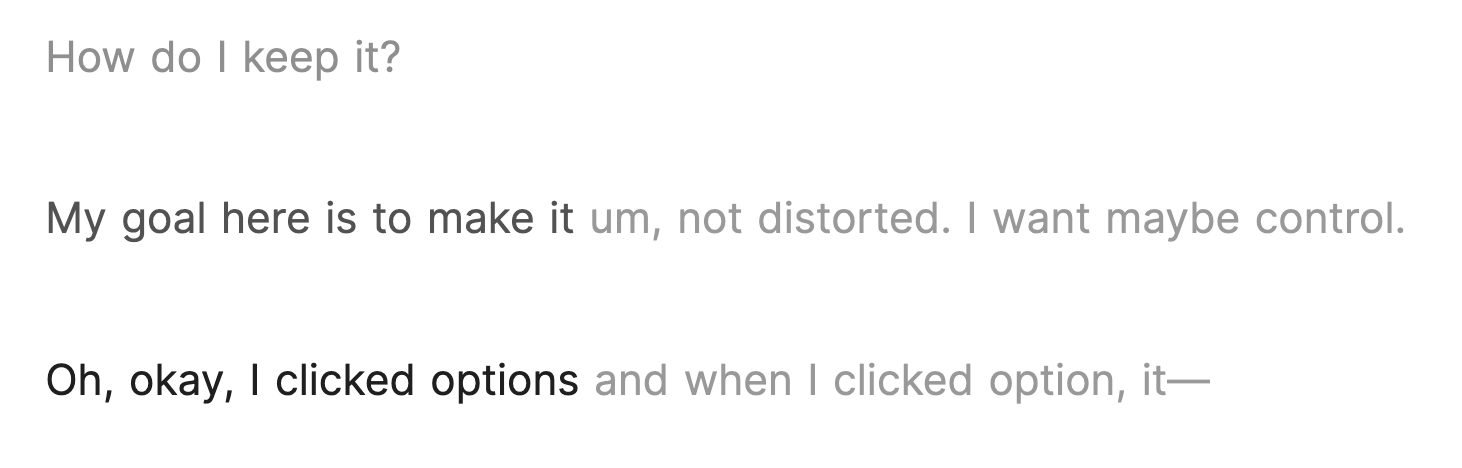}
      \\[-0.5mm]

      \cuedesc{
        Thicker, darker underlines indicated higher energy,
        while dotted underlines indicated very low energy.
      }
      &
      \cuedesc{
        Darker text indicated more energized speech,
        while lighter text indicated lower energy.
      }

    \end{tabularx}
  \end{subfigure}

  \vspace{2mm}

  \begin{subfigure}[t]{\textwidth}
    \caption{\textbf{Speech rate}}
    \label{figdesignrate}

    \begin{tabularx}{\textwidth}{
      @{}
      >{\raggedright\arraybackslash}X
      @{\hspace{5mm}}
      >{\raggedright\arraybackslash}X
      @{}
    }

      \includegraphics[width=\linewidth]{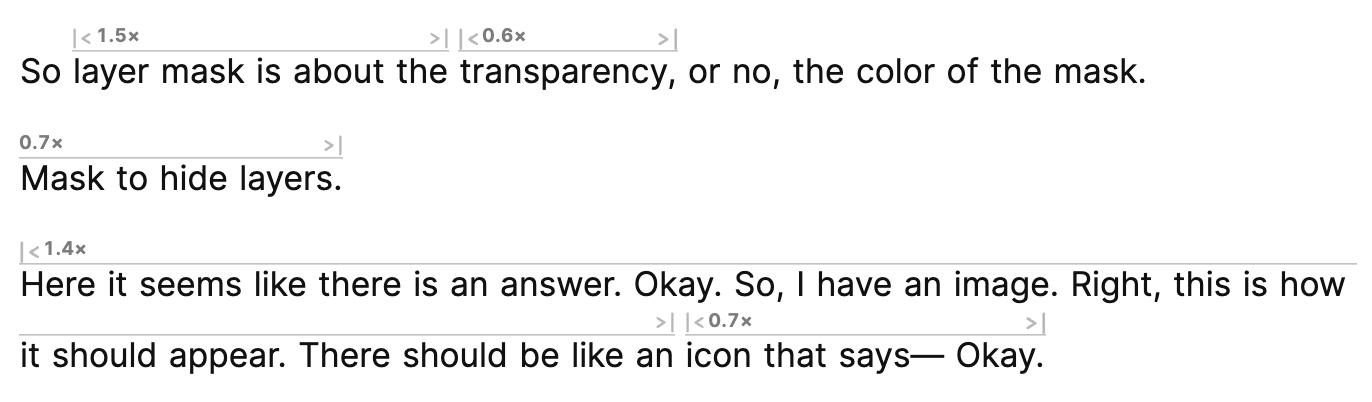}
      &
      \includegraphics[width=\linewidth]{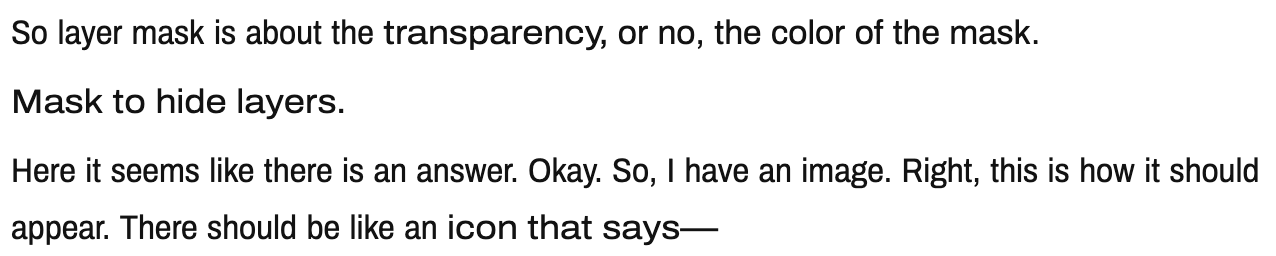}
      \\[-0.5mm]

      \cuedesc{
        Numerical labels showed speech rate relative
        to the speaker's typical pace.
      }
      &
      \cuedesc{
        Condensed text indicated faster speech,
        while expanded text indicated slower speech.
      }

    \end{tabularx}
  \end{subfigure}

  \vspace{2mm}

  \begin{subfigure}[t]{\textwidth}
    \caption{\textbf{Speech continuity}}
    \label{figdesignpauses}

    \begin{tabularx}{\textwidth}{
      @{}
      >{\raggedright\arraybackslash}X
      @{\hspace{5mm}}
      >{\raggedright\arraybackslash}X
      @{}
    }

      \includegraphics[width=\linewidth]{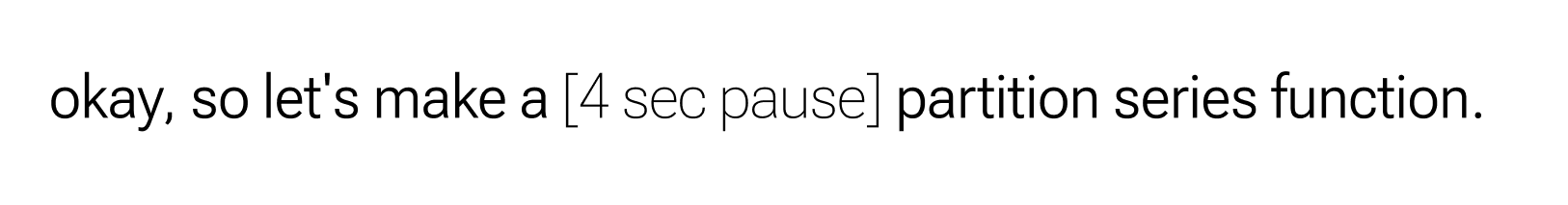}
      &
      \includegraphics[width=\linewidth]{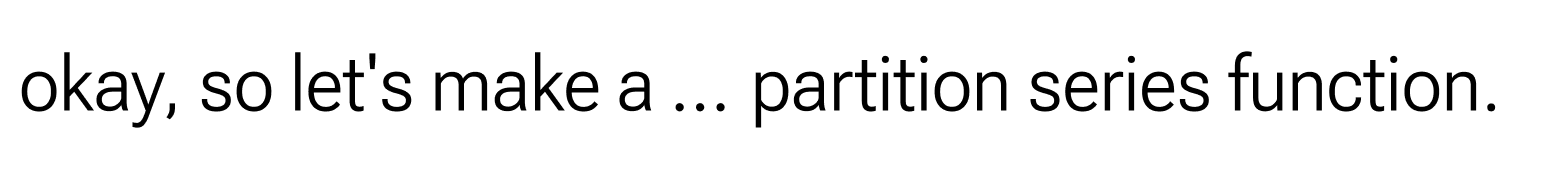}
      \\[-0.5mm]

      \cuedesc{
        Numerical labels marked pauses within a sentence and showed their exact duration.
      }
      &
      \cuedesc{
        Ellipses marked pauses and trailing off, and an em dash for abrupt interruptions, following captioning conventions~\cite{NetflixTimedText}.
      }

    \end{tabularx}
  \end{subfigure}

\caption{\textbf{Alternative encodings evaluated in the representation survey ($N = 36$).} Each row shows the same speech excerpt in an explicit design, which adds a dedicated mark such as an underline or a numerical label, and an implicit design, which conveys the signal through the text itself using color, letter width, or punctuation.}  \label{figauditoryalternatives}

  \Description{
    Three rows compare explicit and implicit representations
    of vocal energy, speech rate, and internal pauses.
  }
\end{figure*}

\subsubsection{Visual Signals}
Visual signals connected what participants said to what was happening on screen. Seven experts relied on interface context like visible UI elements, cursor position, and recent actions to recover information that the transcript cannot preserve. This became especially important when participants used ambiguous deictic words like \inlinequote{this, it, that} [F6] to refer to onscreen objects. In these cases, researchers had to trace the cursor position and surrounding actions to infer \inlinequote{what is the object on screen that they were talking about} [F8]. Interface context could also provide landmarks for locating moments tied to an expert's research question. When a moment was associated with a recognizable UI element or screen, researchers could \inlinequote{find it by fast forwarding} [F8].

Experts also attended to patterns that emerged across actions, including repeated attempts, backtracking, changes in strategy, and deviations from the expected workflow. These patterns were harder to locate because, unlike a distinctive screen or UI element, they could unfold across a sequence of actions and \inlinequote{could happen anytime} [F8]. F3, for example, saw an \inlinequote{edit, execute, edit, execute} loop as a possible sign of fixation, while F4 compared the path participants took with the \inlinequote{user journeys we designed and expected} and noted when users interacted with a feature in a way that was \inlinequote{not how it was originally designed}. Representing the interaction as a user journey could make such patterns easier to scan, revealing where participants became stuck, changed course, or diverged from the intended path.

\begin{figure*}[t]
    \centering
    \includegraphics[width=0.8\textwidth]{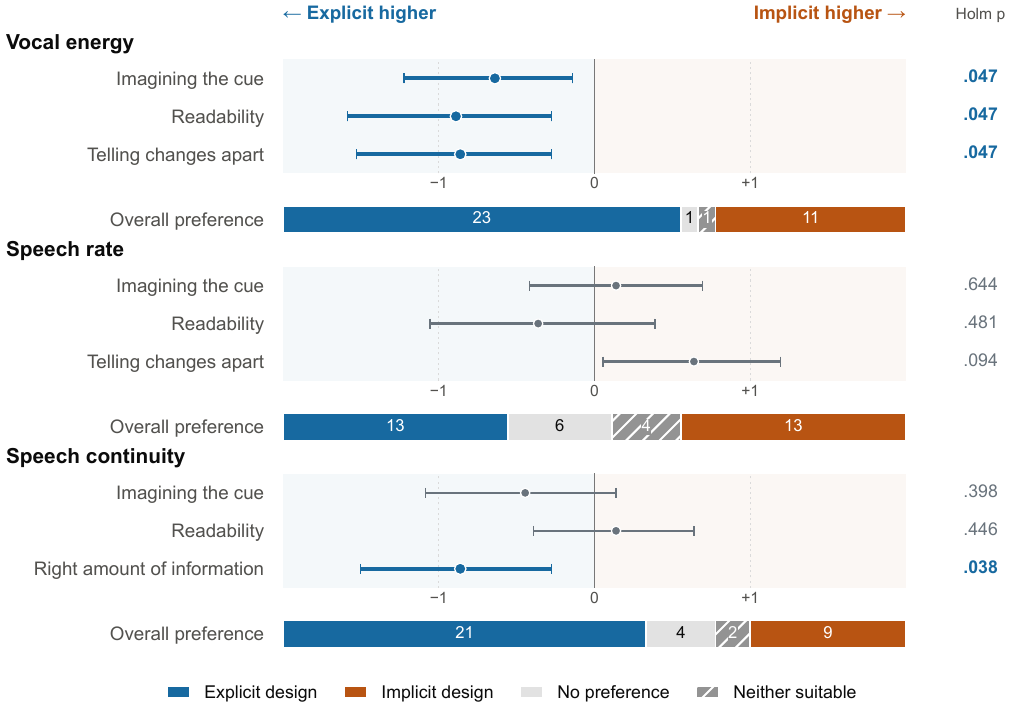}
\caption{\textbf{Representation-survey results ($N=36$).} For each signal, respondents compared the explicit and implicit designs while listening to the corresponding speech. Points show the mean rating difference (implicit $-$ explicit) with 95\% confidence intervals; positive values favor the implicit design, and colored estimates indicate Holm-adjusted $p<.05$ (paired Wilcoxon signed-rank tests). Bars show the number of respondents preferring each design. Respondents favored the explicit design for vocal energy, were evenly divided on speech rate, and leaned explicit for speech continuity.}
\label{fig:design_survey}
\Description{A chart with one section each for vocal energy, speech rate, and speech continuity. For vocal energy, all three ratings significantly favor the explicit design, which 23 respondents preferred, compared with 11 for the implicit design. For speech rate, no rating differs significantly, and 13 respondents preferred each design. For speech continuity, only the rating for the right amount of information differs significantly, favoring the explicit design, which 21 respondents preferred, compared with 9 for the implicit design.}
\end{figure*}

\begin{figure*}[t]
    \centering
    \includegraphics[width=\textwidth]{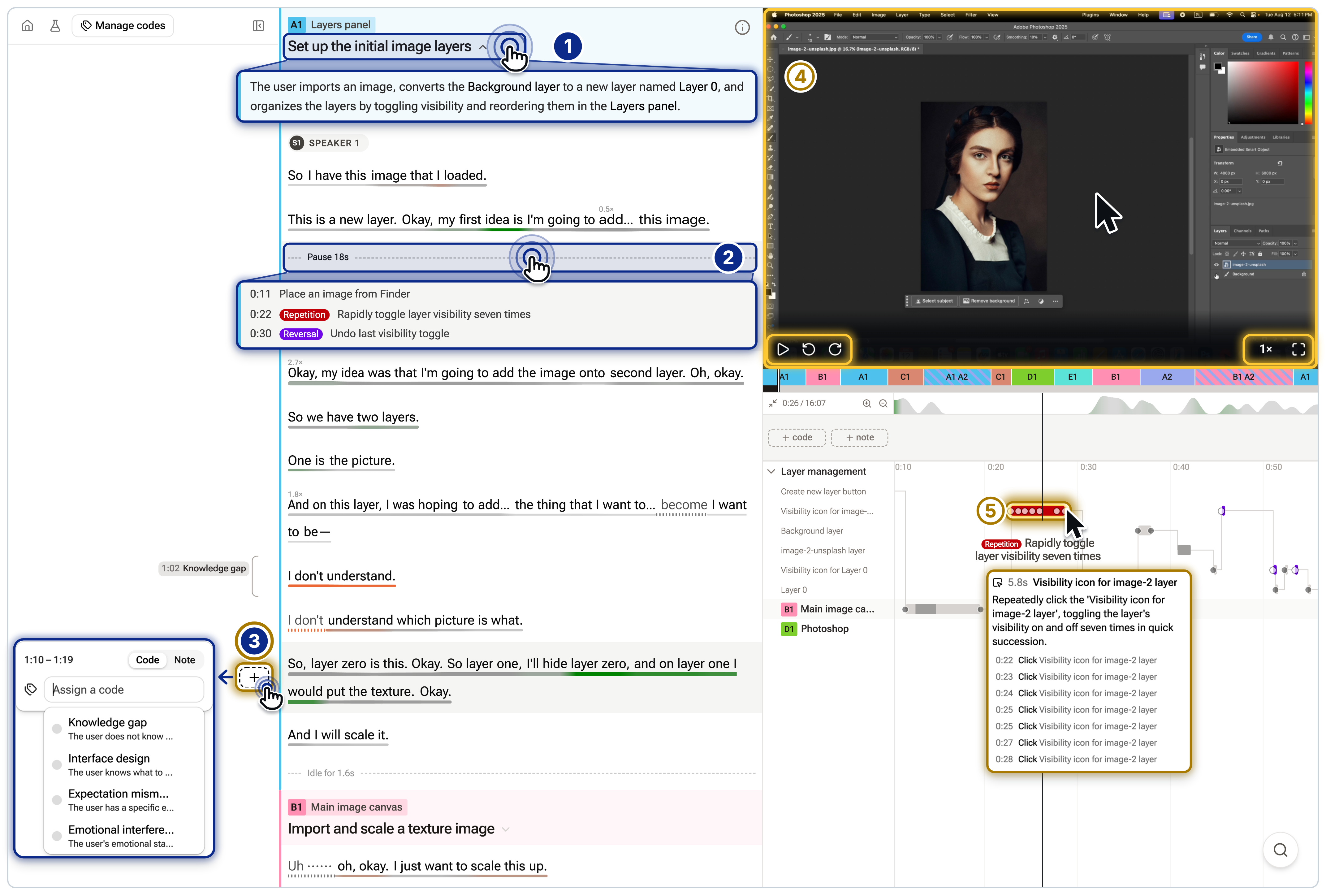}
    \caption{\textbf{The \qayak interface and its on-demand details.} The enriched transcript (center) is the primary working surface, with codes and notes in its left margin. The recording (top right) sits above a strip of color-coded chapters and the user journey (bottom right). All views share one playback position, so navigating in one moves the others to the same moment. During playback, the transcript highlights the current word and scrolls with the recording, and the journey advances with it. Navy marks clicks and what they open; gold marks hovers and what they reveal. (1)~Clicking a chapter title expands a summary of its activity. (2)~Clicking a \textit{Pause} row lists the time-stamped actions that occurred during the silence and flags behavioral patterns among them, here a repetition (toggling a layer's visibility) and a reversal (undoing it). (3)~Hovering beside a transcript line reveals a + button; clicking it opens a menu for assigning a code or writing a note. (4)~Hovering over the recording reveals its playback controls. (5)~Hovering over a span in the user journey shows its duration, description, and constituent events, here repeated clicks on the same visibility icon. Figures~\ref{fig:transcript}--\ref{fig:journey} explain the marks used in the transcript, the chapters, and the journey. The figure combines separate interface states, and some panels are enlarged or repositioned for legibility.}
    \Description{A screenshot of the Qayak interface with five numbered interactions. The transcript is in the center, with codes in its left margin. The recording is at the top right, with a chapter strip and the user journey below it. Navy outlines and hand pointers mark clicks on a chapter title, an 18-second pause, and a plus button beside a transcript line, each with the panel it opens. Gold outlines and arrow pointers mark hovers over the recording, which shows playback controls, and over a red span in the user journey, which shows a card listing seven clicks.}
    \label{fig:system}
    \label{fig:interface}
\end{figure*}

\subsection{Design Goals: From Audiovisual Signals to Analytic Cues}
Reflecting on the design probe, experts saw opportunities for audiovisual cues to support both prospective noticing of noteworthy moments (\COne) and retrospective retrieval of relevant moments (\CTwo). For prospective noticing, F4 compared this support to having \inlinequote{another person to remind you} that it might be \inlinequote{worth double-checking this part of the recording}. Retrospectively, F3 envisioned using the cues during recoding to inspect selected moments \inlinequote{rather than going through the whole thing again}. Audiovisual cues could also support contextualization (\CThree) by reducing the need to hold surrounding details in memory and mentally piece them together. As F8 explained, when information was \inlinequote{visually exposed inline}, \inlinequote{I don't have to calculate that in the back of my head, I can now just see it}.

However, experts cautioned that simply making audiovisual signals available was not enough. Their value depended on how they were represented and integrated into researchers' workflows. We synthesized these considerations into four design goals for distilling low-level, primitive audiovisual signals into meaningful analytic cues.

\textit{\textbf{DG1:} Convey audiovisual information expressively and intuitively.} Cues should help researchers readily grasp how speech was delivered and what was happening onscreen. Presenting raw signals directly creates unnecessary interpretive overhead. Experts did not want to inspect \inlinequote{low-level} [F3] signals such as volume and pitch because mentally decoding them would impose \inlinequote{a lot of cognitive load} [F2]. Audiovisual cues should therefore translate raw signals into intuitive representations that make qualities like how energized the speech sounded immediately perceptible.

\textit{\textbf{DG2:} Surface evidence while preserving interpretive authority.} Cues should help researchers develop their own interpretations by making relevant audiovisual evidence accessible for inspection. Experts expressed greater trust in cues that faithfully described what happened than in labels that imposed an interpretation. F6 noted that they would trust a system to \inlinequote{label things that are orthogonal to my research questions} rather than try to answer them directly. F3 similarly regarded vocal features as more dependable than interpretive labels such as frustration, pointing out that such judgments can differ even among human annotators: \inlinequote{two annotators, we watch the same video, and we have different feelings about that}. Cues should therefore stay close to observable vocal and behavioral evidence, leaving its interpretation to researchers.

\textit{\textbf{DG3:} Visual prominence should not imply analytic importance.} Quiet delivery, pauses, and inactivity can all warrant closer inspection. F8, for example, described pauses as \inlinequote{anchor points} for examining possible confusion or struggle. Yet expressive encodings tend to render quieter or less active states with thinner, smaller, or fainter marks, making them easier to overlook. Cues should therefore keep such moments clearly visible rather than letting signal intensity dictate how much attention they draw.

\textit{\textbf{DG4:} Minimize cognitive load and visual distraction.} Audiovisual cues should support reading and coding without crowding the transcript or pulling attention away from researchers' own annotations. F7 found the design probe \inlinequote{too crowded} and F3 wanted to \inlinequote{mute some of the cues}, echoing prior findings that displaying multiple data streams at once can overwhelm analysts~\cite{fan2020vista,huang2025beyond}. Experts wanted control over how much detail appeared and when. Using progressive disclosure to keep the default view minimal and reveal additional cues on demand can preserve readability as analytic needs evolve~\cite{huang2025beyond}.

\section{\qayak}
\label{sec:qayak}
Building on the formative study, we developed \qayak to support researchers analyzing think-aloud screen recordings. \qayak primarily facilitates the familiarization and coding stages of qualitative analysis~\cite{braun2006using} by translating audiovisual evidence into visual representations that can be readily skimmed, examined, and revisited much like text. It accommodates both deductive and inductive coding, while the specific qualitative approach (e.g., thematic analysis or grounded theory) that guides how codes are developed and synthesized into findings is left to researchers. Appendix~\ref{app:imp} details the implementation.

\subsection{Designing \qayak}

\subsubsection{Distilling Audiovisual Signals into Analytic Cues} 
A central design question was the appropriate level of abstraction for representing vocal delivery. Raw acoustic measures such as pitch and intensity stay close to the signal but are difficult to interpret individually (DG1). Conversely, categorical emotion labels such as ``frustrated'' or ``confused'' are easy to understand but risk imposing interpretations on researchers (DG2). We therefore drew on dimensional models of affect~\cite{gunes2013categorical}, which characterize vocal expression through continuous arousal, valence, and dominance (AVD)~\cite{russell1977evidence,Wagner2022DawnOT}. These dimensions capture perceptual qualities of speech without assigning a specific emotional or analytic meaning. Arousal and valence correspond to vocal energy and tone in our taxonomy, while dominance, presented as assertiveness, captures the hesitant delivery experts associated with struggle and uncertainty. Importantly, the same vocal qualities can support different interpretations: low energy and assertiveness, for example, might reflect confusion, concentration, or disengagement, depending on the surrounding speech and onscreen activity. AVD thus provides an intermediate representation that makes vocal delivery easier to perceive while leaving its meaning open to interpretation.

\subsubsection{Designing Visual Encodings for Audiovisual Cues}
We explored two strategies for encoding vocal energy, speech rate, and speech continuity in a transcript: \textit{explicit} designs add a dedicated mark, whereas \textit{implicit} designs convey the signal through the text itself (Figure~\ref{figauditoryalternatives}). To learn which better conveyed each signal without compromising readability, we surveyed 36 qualitative researchers (Appendix~\ref{app:survey}). Respondents found the cues useful overall and particularly valued visual cues for clarifying ambiguous references to onscreen objects (35/36). No single strategy suited every signal (Figure~\ref{fig:design_survey}), so we drew on respondents' ratings and explanations to decide which qualities of each design to carry forward into \qayak.

\subsection{Interface Overview}
\qayak is organized around an enriched transcript, which serves as the primary working surface (Figure~\ref{fig:system}). Auditory cues are embedded directly in the text, allowing researchers to perceive how something was said as they read. Beside the transcript, the recording preserves the original audiovisual context, while a user journey beneath it summarizes the participant's onscreen activity. All three views are synchronized: selecting a sentence moves the recording and user journey to the corresponding moment, while selecting an action in the journey brings up the surrounding speech and video. Researchers can also hide individual cues to control how much information appears in the transcript (DG4).

For example, in Figure~\ref{fig:system}, the user announces an idea, slows to half their usual speaking pace on ``add... this image,'' and then says nothing for 18 seconds. A conventional transcript would move straight on to the next sentence. In \qayak, the silence has its own row, and expanding it shows that the participant placed an image, repeatedly toggled a layer's visibility, and then pressed undo. The same burst of clicks stands out as a red bar in the user journey, and selecting it takes the researcher to that moment in the recording. There, they can judge for themselves whether the participant was confused or simply comparing layers. Because some cues are model estimates and can be wrong (Appendix~\ref{app:techeval}), every cue stays linked to the moment it describes, so researchers can check it against the recording.

\begin{figure}[t]
    \centering
    \includegraphics[width=\columnwidth]{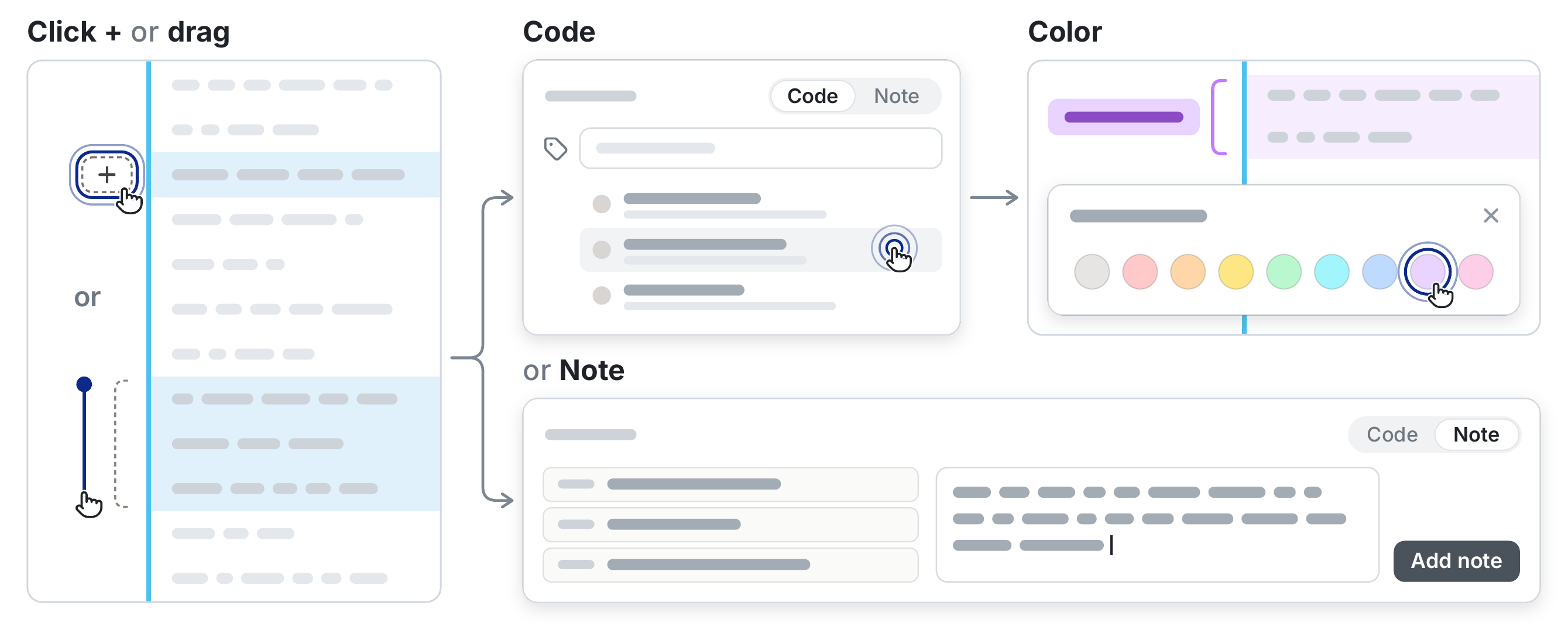}
    \caption{\textbf{Adding codes and notes.} Researchers select a passage by clicking the + button beside a line or by dragging along the transcript margin to cover several lines (left). They then assign a code from the codebook or create a new one (center, top), or switch to \textit{Note} and write an observation beside a list of the actions that occurred during the selection (center, bottom). Each code can be given a color, which marks its label, its bracket in the margin, and the passages it is applied to (right). A moment can carry multiple codes, and researchers can edit codes and adjust their boundaries at any time.}
    \Description{A diagram of the coding workflow. In a transcript panel, a pointer either clicks a plus button beside one line or drags beside three lines. Arrows lead to a Code panel, where a code is chosen from a list, or a Note panel, where a note is written beside a list of actions. From the Code panel, an arrow leads to a color palette where purple is chosen, and the coded passage is shaded purple.}
    \label{fig:coding}
\end{figure}

As interpretations take shape, researchers can attach codes and notes to any sentence or time span (Figure~\ref{fig:coding}). Both appear in the transcript margin and on the journey timeline, aligned with the speech and activity they describe, so the evidence behind a code remains at hand when researchers return to refine it.

\begin{figure*}[t]
    \centering
    \includegraphics[width=\textwidth]{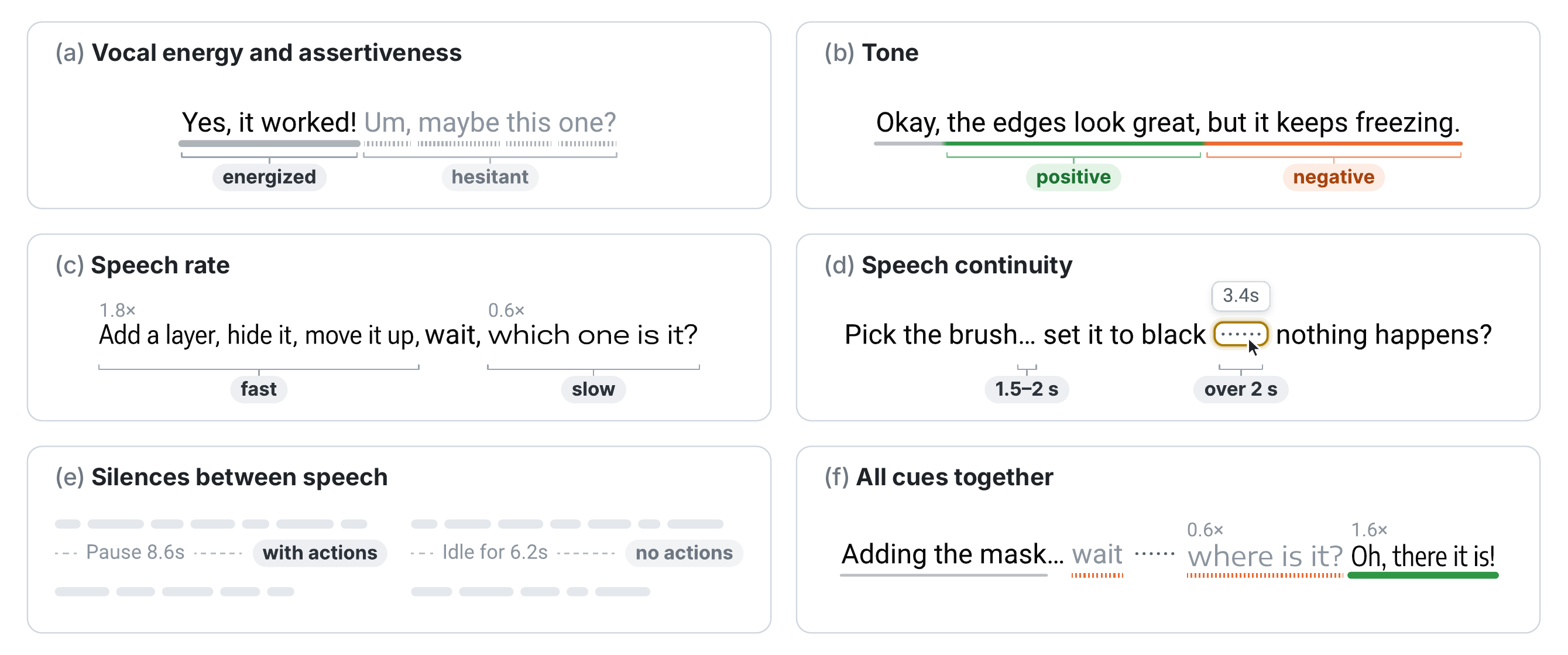}
    \caption{\textbf{Audiovisual cues in the enriched transcript,} shown on constructed think-aloud sentences. Vocal cues are relative to the speaker's own typical delivery. (a)~Underline thickness encodes vocal energy, with thicker lines marking more energized speech and thinner lines more subdued speech. Hesitant, less assertive speech is marked by a dashed underline and lighter letterforms. (b)~Underline color encodes tone, with green marking positive and orange marking negative delivery; greater saturation indicates a stronger departure from the speaker's typical tone (gray). (c)~Letter width encodes speech rate, with condensed letters marking faster speech and expanded letters slower speech. The label at the start of each span gives its rate relative to the speaker's typical pace (e.g., $1.8\times$). (d)~Within an utterance, an ellipsis marks a pause of 1.5--2 seconds and a row of six dots marks a longer one. Hovering over the line reveals the exact duration of the longer pauses. (e)~Silences longer than five seconds, and any at a chapter boundary (e.g., the 1.6-second one in Figure~\ref{fig:system}), appear as dedicated rows, labeled \textit{Pause} when the participant acted during the silence and \textit{Idle} when no onscreen activity was detected. (f)~Cues combine on the same words. Here, a participant searching for a mask sounds negative, hesitant, and slow (dashed orange underline, light expanded letters, $0.6\times$), then positive, energized, and fast on finding it (thick green underline, condensed letters, $1.6\times$).}
    \Description{Six panels, each showing how the transcript marks one kind of cue on an example sentence. Panel a shows a thick underline labeled energized and a dashed underline with gray letters labeled hesitant. Panel b shows a green underline labeled positive and an orange underline labeled negative. Panel c shows condensed letters labeled fast and expanded letters labeled slow. Panel d shows an ellipsis labeled 1.5 to 2 seconds and six dots labeled over 2 seconds, with a tooltip reading 3.4 seconds. Panel e shows a Pause row labeled with actions and an Idle row labeled no actions. Panel f combines the cues in one sentence.}
    \label{fig:transcript}
\end{figure*}

\subsection{Encoding Vocal Signals}
\qayak encodes four vocal signals directly within the transcript: vocal energy, tone, assertiveness, and speech rate (Figure~\ref{fig:transcript}a--c). Because people differ in how they normally sound, each signal is normalized against the speaker's own typical delivery. To limit visual clutter and information overload (DG4), ordinary delivery reads as a gray underline beneath regular type: underline thickness varies continuously with vocal energy, whereas color and dashes mark tone and low assertiveness only where they depart from the speaker's baseline ($|z| \ge 1.5$), and letter width shifts only for the speaker's fastest and slowest speech. Because these four signals map to distinct visual channels---underline thickness, underline color, dash pattern with lighter type, and letter width---they can combine on the same words without obscuring one another (Figure~\ref{fig:transcript}f).

\subsubsection{Vocal Energy, Tone, and Assertiveness} Survey respondents preferred underlines over changes in text color for vocal energy (23 vs.\ 11 of 36), rating underlines significantly higher on clarity, readability, and distinguishing changes (all adjusted $p = .047$; Figure~\ref{fig:design_survey}). We therefore represent energy through underline thickness and encode tone in the color of the same underline, so that a single mark conveys both how energized and how positive or negative the speech sounded. Lighter text or thinner lines alone would make tentative speech easy to overlook, so \qayak pairs lighter letterforms with a dashed underline. Low assertiveness then reads as a distinct mark rather than a weaker one (DG3).

\subsubsection{Speech Rate} Survey preferences were evenly split between font width and numerical labels (13 vs.\ 13 of 36), with no significant rating differences and respondents highlighting complementary strengths. Font width made changes in pace immediately perceptible, while labels communicated their magnitude more precisely. \qayak combines the two: faster speech appears condensed and slower speech expanded, and a label at the start of each span gives its rate relative to the speaker's typical pace.

\subsection{Encoding Temporal Signals}

\subsubsection{Speech Continuity} Brief pauses within speech can signal hesitation, deliberation, or increased cognitive load. More respondents preferred explicit duration labels than inline punctuation (21 vs.\ 9 of 36), and they rated labels as giving closer to the right amount of information ($p = .038$). However, they also valued how punctuation kept pauses within the natural flow of speech. To avoid crowding the text with labels (DG4), \qayak marks pauses inline and reveals the exact durations of longer ones on hover (Figure~\ref{fig:transcript}d).

\subsubsection{Silences Between Speech} Long silences between utterances often occur when participants are deeply engaged with the task but no longer verbalizing their thoughts. They can signal active thinking, heightened cognitive effort, or struggle, yet conventional transcripts leave little trace of them. \qayak gives silences longer than five seconds rows of their own, giving them space alongside speech (DG3). Each row is labeled ``Pause'' if onscreen activity occurred or ``Idle'' if none was detected (Figure~\ref{fig:transcript}e). Expanding a Pause row reveals the actions performed during the silence, turning a gap in the transcript into evidence that researchers can inspect.

\subsection{Encoding Visual Signals}
\subsubsection{Segmenting the Session by Interface Region} 
\begin{figure}[t]
    \centering
    \includegraphics[width=\columnwidth]{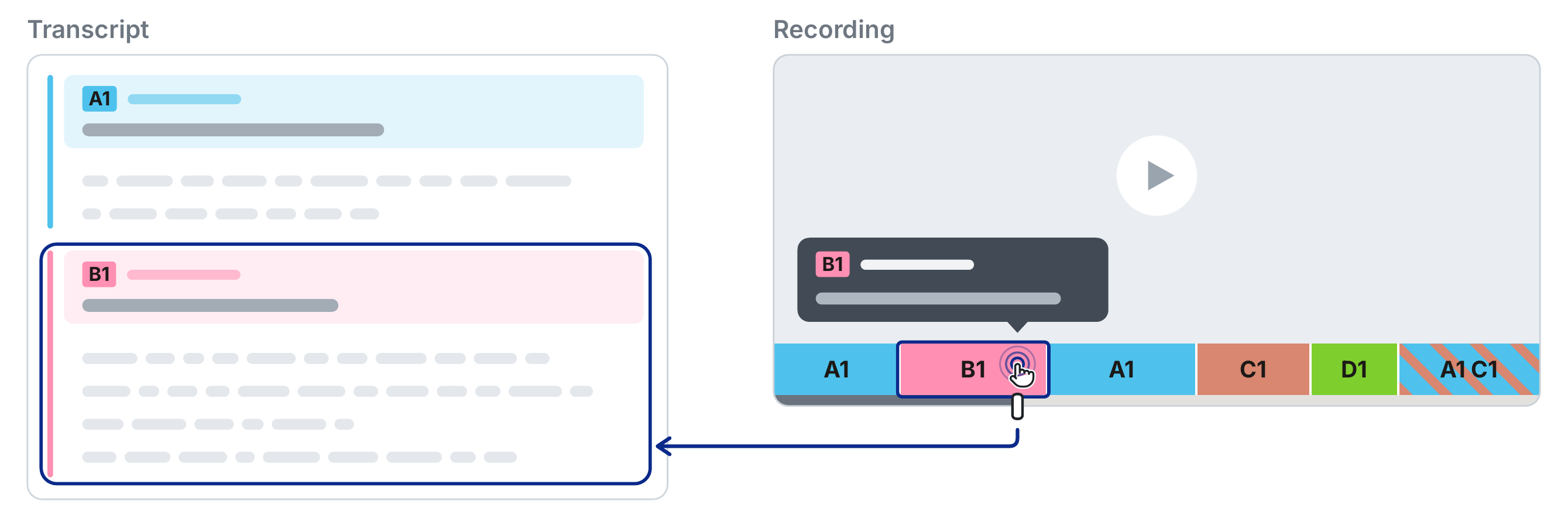}
    \caption{\textbf{Navigating by chapter.} Each chapter takes the color and label of the interface region in use (e.g., A1 or B1). These recur in the chapter headings and the rail beside the transcript (left) and in the chapter strip beneath the recording (right), where segment width reflects how long each chapter lasted. The strip gives an overview of where the participant worked and when they returned to an earlier region, as with A1 here. Hovering over a segment shows the chapter's label and title, and clicking it moves both the recording and the transcript to that chapter (here, B1). Striped segments, such as A1 C1, mark work across two regions.}
    \Description{A diagram with a transcript on the left and a recording on the right. A strip of colored, labeled chapters runs below the recording in the order A1, B1, A1, C1, D1, and a striped A1 C1. Chapter B1 is being clicked, a tooltip shows its label and title, and an arrow points to the matching, outlined B1 chapter in the transcript.}
    \label{fig:chapters}
\end{figure}

As participants work through a task, their actions often remain within one interface region, such as a canvas, panel, or dialog, and a shift to another region can indicate that they have moved to a different task. \qayak infers onscreen actions directly from the recording, without instrumenting the application, and uses these shifts to divide the session into chapters, each with a title and an expandable summary of its activity (Figure~\ref{fig:chapters}). Chapters give a long recording a visible outline: researchers can skim the overall course of a session before reading closely, or return to a moment they remember by where it took place. Each region also keeps the same color and label across the transcript, recording, and journey, helping researchers recognize the same context as they move between views (DG4).

\subsubsection{Representing User Journey and Behavioral Patterns} 
\begin{figure}[t]
    \centering
    \includegraphics[width=\columnwidth]{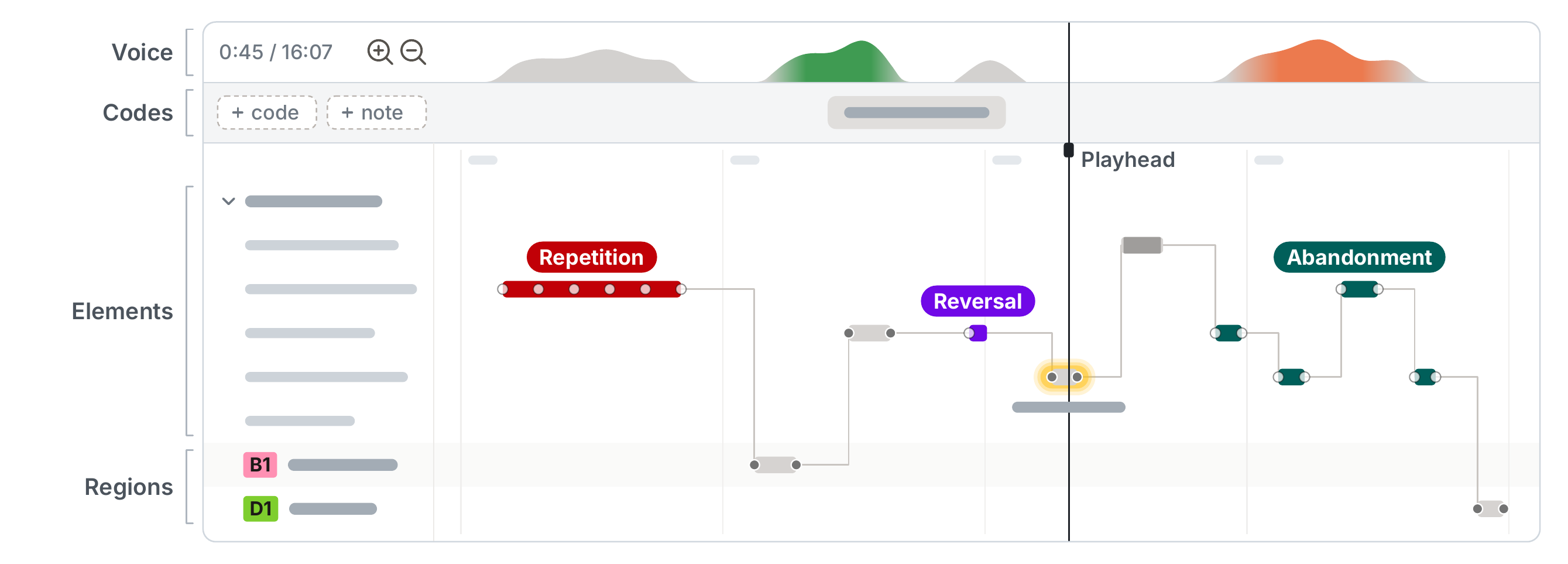}
    \caption{\textbf{The user journey panel.} Time runs from left to right, and the vertical line marks the current playback position, with the current span highlighted in yellow. \textit{Voice} summarizes vocal delivery over time: height encodes vocal energy, and color encodes tone (green for positive, orange for negative). \textit{Codes} shows the codes and notes researchers have applied. Below, each row is an interface \textit{element} or \textit{region}, and regions keep their chapter colors and labels. The position and length of a bar show when an interaction occurred and how long it lasted. Within bars, dots mark discrete actions, such as clicks, and darker blocks mark continuous ones, such as typing or dragging. Lines connect successive spans, tracing how the participant moved through the interface; a zigzag between two rows, for example, shows the participant switching back and forth. Bar color marks three behavioral patterns: \textit{repetition} (red), repeated attempts at the same action; \textit{reversal} (violet), an action that undoes earlier work; and \textit{abandonment} (teal), an interaction left unfinished.}
    \Description{A timeline with a voice waveform at the top, a row for codes below it, then rows for interface elements, and rows for interface regions at the bottom. The waveform has one green and one orange section. Bars connected by lines step between rows from left to right. Labels mark a red repetition bar, a violet reversal bar, and a group of teal abandonment bars. A vertical playhead crosses a highlighted bar.}
    \label{fig:journey}
\end{figure}

While chapters show where the participant was working, the user journey shows what they did there (Figure~\ref{fig:journey}). Within each chapter, \qayak groups consecutive actions on the same interface element into a span, drawn as a bar on that element's row with the individual actions visible inside it. This preserves both the broader progression of activity and the timing and concentration of individual actions (DG1). The journey also helps with ambiguous references: when a participant says ``this one,'' it shows which element they were working with at the time.

Bar color marks three behavioral patterns that may indicate usability issues: repetition, reversal, and abandonment. Experts in our formative study looked for repeated attempts and backtracking, and prior work has used backtracking to detect usability problems~\cite{akers2012backtracking}. \qayak labels what happened onscreen and leaves its cause to researchers (DG2).

Lines connecting successive spans reveal broader patterns, such as switching back and forth between two elements or returning to an earlier one after exploring alternatives. To examine a pattern more closely, researchers can open a span to see its description and constituent events, each linked to the recording.

\section{User Study}
To examine whether \qayak helps researchers address the challenges identified in our formative study, we conducted a within-subjects study with 14 researchers. Each participant analyzed two think-aloud screen recordings, one using \qayak and one using an otherwise identical baseline without audiovisual cues. They completed three tasks designed to simulate an evolving usability analysis: auditing an AI-generated initial coding pass against a predefined codebook, revisiting the data under a new analytic question, and developing codes inductively. We investigated the following research questions:

\begin{itemize}
    \item \textbf{RQ1:} How does \qayak affect researchers' ability to notice (\COne), retrieve (\CTwo), contextualize (\CThree), and code relevant moments?
    \item \textbf{RQ2:} How does \qayak shape the way researchers explore and analyze think-aloud recordings?
    \item \textbf{RQ3:} What benefits and limitations do researchers perceive when using \qayak?
\end{itemize}

\subsection{Study Materials}
We sourced our study materials from GUIDE~\cite{yang2026guide}, a dataset of novice users completing open-ended software tasks while thinking aloud. Their exploration, mistakes, and discoveries provided a rich mix of behavior and verbal data for qualitative analysis. We selected two Photoshop recordings with different tasks to keep the software context consistent while varying users' goals and the ways they learned relevant features. Each recording was trimmed to approximately 15 minutes to keep the analysis manageable within a single two-hour study session.

\begin{table}[t]
\centering
\caption{\textbf{Characteristics of the two study recordings.} Both recordings capture novice users completing Photoshop tasks, but differ substantially in verbalization, silent gaps, unspoken activity, and vocal delivery, providing contrasting audiovisual profiles for evaluating \qayak.}
\label{tab:study_material}
\begin{tabularx}{\linewidth}{@{}l>{\raggedright\arraybackslash}X>{\raggedright\arraybackslash}X@{}}
\toprule
Measure & Recording A & Recording B \\
\midrule
Task                   & Blend two images into a composite & Create and apply a patterned background \\
Duration (min)         & 16.1 & 15.1 \\
Speech share (\%)      & 52.9 & 29.3 \\
Gaps $> 5$\,s          & 19   & 42   \\
Unspoken actions (\%)  & 45.5 & 65.8 \\
Negative delivery (\%) & 18.8 & 32.7 \\
Positive delivery (\%) & 18.4 & 15.6 \\
High arousal share (\%) & 23.7 & 17.6 \\
\bottomrule
\end{tabularx}
\end{table}

\begin{table*}[t]
    \centering
    \caption{Codebook for identifying sources of interaction friction in Task 1. Examples illustrate each code using scenarios outside the study's image-editing task.}
    \label{tab:codebook}
    \small
    \renewcommand{\arraystretch}{1.15}
    \begin{tabularx}{\textwidth}{
        @{}
        >{\raggedright\arraybackslash}p{0.16\textwidth}
        >{\raggedright\arraybackslash}X
        >{\raggedright\arraybackslash}X
        @{}
    }
        \toprule
        \textbf{Code} & \textbf{Definition} & \textbf{Example} \\
        \midrule
        Interface design
        & The user knows what to do, but the interface makes it difficult to find, access, or use the relevant controls, or the interface is confusing, misleading, or otherwise not clear.
        & They want to cancel a subscription, and the cancel button is buried three menus deep in account settings. \\
        \addlinespace

        Knowledge gap
        & The user does not know how to accomplish a task. The interface may be clear, but the user lacks the knowledge to use it correctly.
        & The user wants to sort a table by two columns, but does not know that the interface requires adding a secondary sort rule. \\
        \addlinespace

        Emotional interference
        & The user's emotional state affects their subsequent interaction that impedes progress, e.g., they give up or rush through a task, repeatedly acting without thinking, or clicking around randomly.
        & After several failed attempts, the user becomes visibly frustrated and rapidly repeats the same action without checking the result, then abandons the approach. \\
        \addlinespace

        Expectation mismatch
        & The user has a specific expectation of how the interface, action, or workflow should behave, but the interface behaves differently from what they expected.
        & The user swipes an item to the left expecting to delete it, based on behavior learned in similar apps, but the gesture instead opens an options menu. \\
        \bottomrule
    \end{tabularx}
\end{table*}

We intentionally chose recordings with contrasting patterns of verbalization and interaction to test \qayak under distinct conditions, particularly when the user verbalizes less of their thoughts and actions (as is common in user studies). As summarized in Table~\ref{tab:study_material}, the user in Recording A primarily learned through trial and error while frequently articulating tentative goals and progress, resulting in more speech and longer utterances. In Recording B, the user relied more heavily on external resources to guide exploration and verbalized much less, leaving longer silences and more actions outside transcribed speech. The recordings also differed in vocal profile: Recording B showed flatter, more negative delivery, while Recording A was more activated and expressive.

\subsection{Study Design and Participants}
We used a within-subjects design, counterbalancing interface order and recording assignment. Each participant analyzed one recording with \qayak and the other with the baseline, which was identical to \qayak except that all audiovisual cues were removed. The layout, synchronized navigation, video playback, and coding interactions remained the same. This isolates the contribution of audiovisual cues.

We recruited 14 participants through convenience sampling, social media outreach, and snowball sampling (Appendix~\ref{app:participants}). All worked in HCI or adjacent fields and had prior experience analyzing audiovisual data. Ten participants reported three to five years of qualitative research experience, two reported six to ten years, and two reported less than one year. Twelve were PhD students, including four junior and eight senior students, and two were faculty members.

Interface order was balanced: seven participants used \qayak first and seven used the baseline first. Each recording was analyzed with each interface by seven participants. Recording order was approximately balanced, with eight participants viewing Recording A first and six viewing Recording B first.

\subsection{Tasks}
\label{sec:tasks}
\subsubsection{Task 1: Reviewing an Initial Coding Pass (25 min)}
Participants first identified friction moments in the recording and coded the cause of each difficulty using a predefined codebook (Table~\ref{tab:codebook}), primarily informed by the User Action Framework~\cite{UAF}. Because coding a 15-minute recording from scratch could exceed the time available in a two-hour session, we provided an AI-generated initial coding pass and asked participants to audit it for errors and omissions.

Correcting existing annotations required participants to contextualize the evidence around marked moments (C3), while finding omissions required them to independently notice friction the AI had missed (C1). This allowed us to examine whether \qayak could help researchers detect noteworthy moments as they worked through the data. The setup also reflects an emerging practice in AI-assisted qualitative analysis, in which AI produces an initial analysis that researchers review and refine~\cite{Fan2022HumanAICF,LpezFierro2024MakingHC}.

We generated the initial coding with Gemini 2.5 Pro, providing the original recording along with the same transcript and interaction log available in \qayak, with the temperature set to 0 to reduce sampling variability. The resulting annotations were fixed across conditions, so participants reviewed the same codes regardless of interface. We also told participants that the AI had access to the full recording, not just the transcript.

\subsubsection{Task 2: Revisiting the Data with a New Focus (5 min)}
The second task simulated re-coding. Participants returned to the same recording with a different analytic question: identifying \emph{realization moments} when the user figured something out, such as discovering how to use a feature or recovering from a mistake. This allowed us to examine whether \qayak could help researchers return to familiar data and locate moments that became newly relevant under a different analytic lens (C2). We imposed a five-minute limit to discourage another full viewing, requiring participants to navigate selectively and find as many realization moments as possible.

\subsubsection{Task 3: Inductive Coding of Realizations (10 min)}
The third task simulated inductive coding. Participants revisited each realization moment from Task 2 and developed their own codes for how the user arrived at it (e.g., through trial and error). No predefined codebook was provided, and participants were encouraged to reuse codes across similar cases. This task required participants to connect speech with onscreen activity and reconstruct how each realization unfolded over time. It therefore reproduced the contextualization challenge (C3), allowing us to examine whether \qayak could reduce the effort of reconstructing and interpreting audiovisual evidence.

\subsection{Procedure}
Two researchers conducted the studies remotely. After consent, we introduced the study and familiarized participants with the basic interface controls, including navigation and coding. When participants first encountered \qayak, they received a 10-minute tutorial on its audiovisual cues and additional features.

Task instructions were revealed only when each task began. Participants first completed Task~1 with one recording and interface, then switched to the other recording and interface for Task~1. They then returned to the first recording for Tasks~2 and~3, before repeating these tasks with the second recording. This sequence introduced a gap between the initial coding and the later revisiting of each recording, reducing reliance on immediate recall when searching for realization moments in Task~2. It also mirrored the re-coding process, in which researchers return to familiar data as new questions emerge. Earlier annotations remained available, and each recording stayed paired with the same interface throughout the study.

Participants completed task-specific survey items immediately after each task in each condition. After all tasks, we conducted a 15-minute semi-structured interview about their experiences with both interfaces, their strategies for using \qayak, and how the audiovisual cues influenced their analysis.

\subsection{Data Collection and Analysis}
We collected participants’ final codes, survey responses, interaction logs, and interview accounts to examine their coding outcomes, working strategies, and perceived benefits and limitations.

\subsubsection{Coding Outcomes} We evaluated Tasks 1 and 2 against expert reference codes and Task 3 through expert ratings of participants' open codes.

\emph{Reference Codes.} Two experts independently coded friction and realization moments in both recordings using a plain interface, blind to \qayak's cues. We considered two coded spans to agree if they had the same label and overlapped by more than 50\% of the longer span. Spans coded by only one expert were counted as disagreements. Initial agreement between the experts was moderate (Cohen’s $\kappa=0.571$). To build the consensus reference, we merged each agreeing pair by taking the union of its spans. The experts then discussed every unmatched span to decide whether it represented a relevant moment, which code to apply, and where its boundaries fell.

\emph{Open Code Ratings.} Because participants generated their own codes in Task 3, no single reference existed and multiple interpretations could be equally valid. Instead, two experts independently rated all 28 sets of open codes while blind to participant identity and interface condition, using the rubric of Montes et al.~\cite{MontesRubric}: \textit{Specificity} assessed whether codes captured precise and distinct meanings. \textit{Alignment with data} assessed whether codes accurately reflected what happened in the recording. \textit{Diversity} assessed whether the codes offered diverse insights that could support meaningful themes. We averaged the experts’ ratings for each dimension.

\subsubsection{Survey Measures}
We used seven-point Likert scales to measure participants’ perceived confidence and ability to identify relevant moments, understand their context, and make coding decisions with each interface. Participants answered the same questions for \qayak and the baseline, with task-specific items completed immediately afterward. We also measured perceived workload using NASA-TLX~\cite{hart1988development} on an 11-point scale.

\subsubsection{Interaction Patterns}
We logged all frontend interactions\footnote{Due to technical issues, P1's Task 1 log and P2's Task 2 log were excluded because they were incomplete or missing.}, including navigation, playback, and coding actions. Because interaction traces cannot reliably reveal what participants were attending to at any given moment~\cite{huang2012user}, we focused on \textit{active navigation}: instances where participants deliberately moved to a different point in the recording rather than continuing sequentially. We examined how often participants navigated, where they moved, and how long they watched between actions. To characterize where participants ultimately directed their coding, we measured the alignment between coded spans and audiovisual cues using \textit{vocal cue strength} and \textit{cue coverage}. \textit{Vocal cue strength} captured the intensity of vocal cues within coded speech, whereas \textit{cue coverage} measured the proportion of a coded span overlapping action or pause cues. 

\subsubsection{Statistical Analysis}
We fitted linear mixed-effects models for coding outcomes, questionnaire ratings, workload, and interaction measures, with interface, recording, and session order as fixed effects and a random intercept for participant~\cite{bates2015fitting, kuznetsova2017lmertest}. Cue alignment was analyzed separately for each task, recording, and cue using ordinary least-squares regression with interface and session order as predictors~\cite{seabold2010statsmodels}. We report adjusted \qayak-minus-Baseline differences with 95\% confidence intervals; Appendix~\ref{app:stats} gives details.

\subsubsection{Qualitative Analysis}

Two authors analyzed the interview transcripts using applied thematic analysis~\cite{guest2012applied}. They first developed a shared codebook based on the research questions and recurring patterns in the data, then independently coded two transcripts to assess inter-rater reliability ($\kappa=0.778$). After resolving disagreements through discussion and refining the codebook, they applied it to code the remaining transcripts individually. Finally, they grouped related codes into higher-level themes capturing participants' analytic strategies, perceived benefits, and limitations of \qayak.
\section{Results}
We organize our findings around the three research questions.

\subsection{RQ1: Coding Outcomes}
\begin{figure*}[t]
    \centering
    \includegraphics[width=1\textwidth]{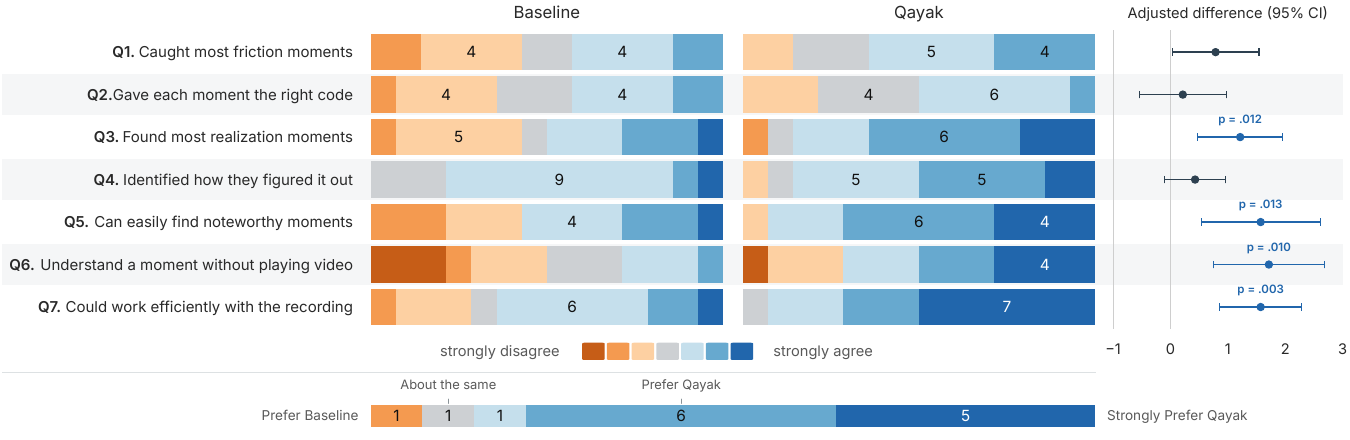}
    \caption{\textbf{Participant-reported analytic capability and confidence with \qayak and the baseline ($N=14$).} Ratings use seven-point scales, with higher values indicating stronger agreement or confidence. Error bars show 95\% confidence intervals; statistical comparisons use mixed-effects models, with significance determined after Holm correction for multiple comparisons.}
    \label{fig:survey}
    \Description{Stacked bar charts of participants' seven-point ratings of seven statements, shown side by side for the baseline and Qayak, next to the adjusted difference for each statement. Ratings are higher with Qayak on all seven statements. The differences are significant for finding realization moments, finding noteworthy moments, understanding a moment without playing the video, and working efficiently. A final bar shows that 12 of 14 participants preferred Qayak.}
\end{figure*}

Table~\ref{tab:coding-performance} reports coding outcomes and Figure~\ref{fig:survey} reports participants' self-rated capability and confidence. Overall, participants preferred \qayak (12/14) and reported working more efficiently with it ($p = .003$).

\begin{table}[t]
\centering
\footnotesize
\caption{\textbf{Coding outcomes across the three study tasks.}
Tasks 1 and 2 report precision, recall, and F1 against expert reference codes; Task 3 reports expert ratings of participants' open codes. $\Delta$ denotes the adjusted \qayak{} minus Baseline difference.}
\label{tab:coding-performance}
\setlength{\tabcolsep}{3pt}
\renewcommand{\arraystretch}{1.1}
\begin{tabular*}{\columnwidth}{@{\extracolsep{\fill}}lrrlr@{}}
\toprule
Metric & Baseline & \qayak{} & $\Delta$ [95\% CI] & $p_{\mathrm{Holm}}$ \\
\midrule
\multicolumn{5}{@{}l}{\textit{Task 1: Friction coding}} \\
Precision & 51.2 & 55.6 & +4.34 [\textminus{}5.74, 14.42] & 0.766\phantom{\textsuperscript{*}} \\
Recall & 31.5 & 39.7 & +8.17 [3.59, 12.75] & \textbf{0.014}\textsuperscript{*} \\
F1 & 37.3 & 44.8 & +7.54 [2.68, 12.39] & \textbf{0.029}\textsuperscript{*} \\
\addlinespace[3pt]
Localization precision & 85.7 & 85.6 & \textminus{}0.10 [\textminus{}9.12, 8.92] & 0.981\phantom{\textsuperscript{*}} \\
Localization recall & 57.1 & 62.1 & +5.03 [\textminus{}2.84, 12.89] & 0.750\phantom{\textsuperscript{*}} \\
Localization F1 & 66.0 & 70.6 & +4.64 [\textminus{}2.94, 12.22] & 0.750\phantom{\textsuperscript{*}} \\
\midrule
\multicolumn{5}{@{}l}{\textit{Task 2: Realization coding}} \\
Precision & 54.2 & 74.6 & +19.61 [\textminus{}0.69, 39.91] & 0.057\phantom{\textsuperscript{*}} \\
Recall & 26.7 & 45.1 & +18.49 [4.52, 32.46] & \textbf{0.031}\textsuperscript{*} \\
F1 & 35.1 & 54.5 & +18.99 [4.93, 33.04] & \textbf{0.031}\textsuperscript{*} \\
\addlinespace[3pt]
Final precision & 59.1 & 74.6 & +15.20 [\textminus{}2.10, 32.49] & 0.079\phantom{\textsuperscript{*}} \\
Final recall & 32.9 & 54.6 & +22.21 [9.71, 34.72] & \textbf{0.004}\textsuperscript{*} \\
Final F1 & 41.5 & 61.4 & +19.99 [7.52, 32.47] & \textbf{0.006}\textsuperscript{*} \\
\midrule
\multicolumn{5}{@{}l}{\textit{Task 3: Open coding}} \\
Alignment with data & 3.25 & 3.46 & +0.21 [\textminus{}0.11, 0.54] & 0.341\phantom{\textsuperscript{*}} \\
Specificity & 2.93 & 3.00 & +0.07 [\textminus{}0.14, 0.28] & 0.462\phantom{\textsuperscript{*}} \\
Diversity & 2.46 & 2.82 & +0.36 [0.02, 0.69] & 0.118\phantom{\textsuperscript{*}} \\
\bottomrule
\end{tabular*}
\end{table}

\subsubsection{Participants Correctly Coded More Friction Moments with \qayak} In Task 1, \qayak increased the recall of correctly coded friction moments from 31.5\% to 39.7\% ($p = .014$), while precision did not differ significantly across conditions. This measure required participants to both identify friction and assign the correct code. When code correctness was disregarded, localization recall also increased from 57.1\% to 62.1\%, although the difference was not significant. Participants also reported that noteworthy moments were easier to spot with \qayak ($p = .013$), noting in interviews that \qayak helped them pick up subtle signs of friction and triage which parts to inspect more closely.

Eight participants noted that audiovisual cues made subtle signs of friction stand out while scanning. P6 explained that an \inlinequote{I don't know} might appear \inlinequote{very neutral and subtle} in plain text and \inlinequote{wouldn't read like something useful}, whereas its strongly negative tone in \qayak prompted them to look into it: \inlinequote{why are they saying this in such a negative way?} [P6]. Similarly, P4 and P5 found hesitant and low-energy speech easier to spot because of the \inlinequote{dotted underline} [P4], which helped \inlinequote{quickly notice that there might be some difficulties} [P5]. Temporal cues also made otherwise easy-to-miss patterns stand out. P1 pointed out that plain transcripts provided \inlinequote{no sense of time}, making it hard to recognize temporal patterns like long pauses.

Four participants described how \qayak helped them anticipate where closer inspection might be worthwhile. For example, they paid more attention when the user journey became visibly \inlinequote{busy} with concentrated activity, such as when a user started \inlinequote{rapidly toggling and undoing things} [P4]. These patterns gave researchers an early indication of where to look next, directed their attention, and \inlinequote{alerted me to some patterns that I wouldn't have necessarily seen} [P11].

\subsubsection{Participants Retrieved More Realization Moments with \qayak} \label{sec:retrieval}
In Task 2, participants identified realization moments more successfully using \qayak within the same five-minute time limit. Recall increased from 26.7\% to 45.1\% ($\Delta = 18.49, p = .031$) while participants also reported higher confidence that they had found most realizations ($p = .012$).

Importantly, this advantage was not simply a result of helping participants search faster under the five-minute time constraint. In Task 3, participants could continue adding realizations while open coding, giving them another opportunity to revisit the recording and recover moments they had missed. Yet the gap remained and even widened: final recall reached 54.6\% with \qayak compared with 32.9\% in the baseline ($\Delta = 22.21, p = .004$). This suggests that participants in the Baseline condition might still be unable to recover certain realizations, even with more time and a second round of coding. We discuss this further in RQ2.

\begin{figure*}[t]
    \centering
    \includegraphics[width=1\linewidth]{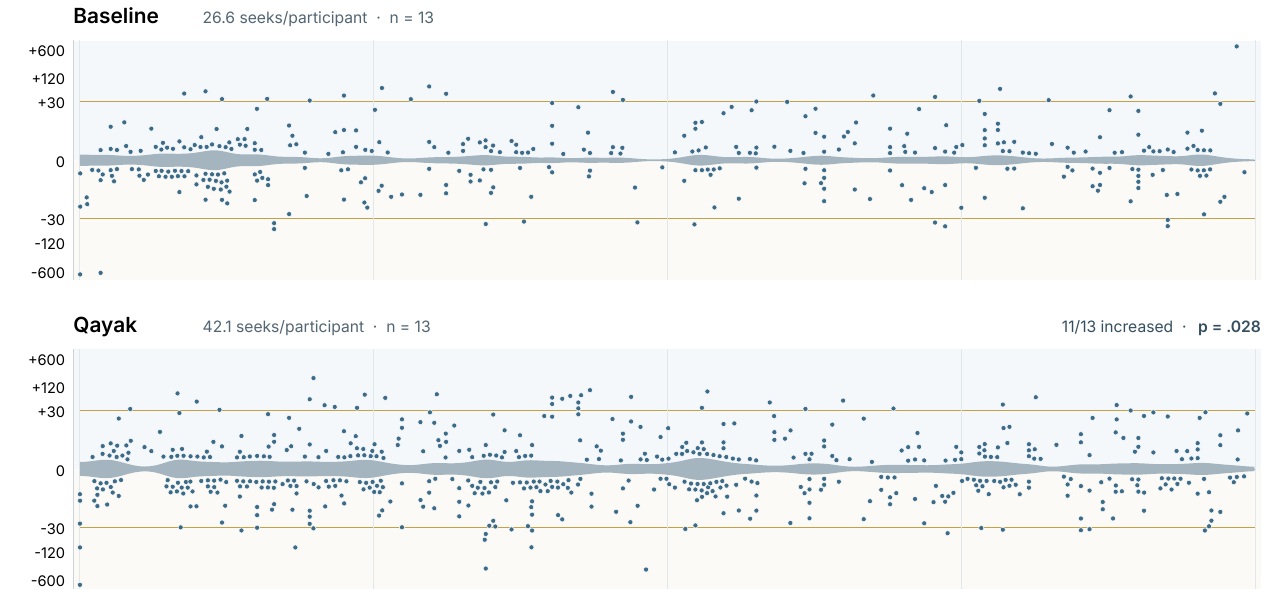}
    \caption{\textbf{Active navigation during Task 1.} We counted each \textbf{seek}, i.e., a deliberate jump to another point in the recording rather than following playback. Each trace connects the starting position of a seek to its destination, showing where and how far participants moved. Traces are denser with \qayak, reflecting more frequent active exploration.}
    \label{fig:t1_seek}
    \Description{Two scatter plots, one for the baseline and one for Qayak, showing where in the recording each seek happened and how far it jumped forward or backward. Participants averaged 26.6 seeks with the baseline and 42.1 with Qayak, so the Qayak plot is denser.}
\end{figure*}

\subsubsection{\qayak Reduced the Effort of Reconstructing Audiovisual Context for Coding Decisions} Participants reported being better able to understand what happened in a segment without playing the video with \qayak ($p = .01$). Confidence in their coding decisions (Q2, Q4) and expert ratings of Task 3 coding quality were also numerically higher with \qayak.

In the baseline, participants often had to replay surrounding segments, remember earlier events, and mentally organize speech and actions across time. \qayak instead laid out action sequences, pauses, and behavioral patterns directly for visual inspection, externalizing the context participants would otherwise have had to reconstruct themselves. This cognitive offloading allowed participants to spend less effort on reconstructing what had happened and more on interpreting what those events meant for their analysis. P6 and P14, for example, found behavioral patterns easy to miss in the recording with the baseline because following small cursor movements across time made it difficult to see \inlinequote{the full picture} of how individual actions formed a larger sequence or pattern. P4 similarly observed that the user journey made the user's \inlinequote{juggling between different places and elements} more apparent, which they might have otherwise missed in the baseline. As P4 put it:

\blockquote{Because a lot of information in the recording is sort of transformed into visualization or text, I don't really need to rewatch it to understand the user's journey.}

Beyond reducing the contextualization burden (C3), audiovisual cues in \qayak also helped participants evaluate alternative explanations and make finer-grained coding judgments. P5, for example, encountered a segment with many rapid clicks that could plausibly reflect either active exploration or frustration, but the pattern of rage clicking in the user journey and strongly negative vocal delivery led them to interpret the behavior as emotional interference rather than ordinary exploration. P1 likewise described a clearer sense of \inlinequote{what neighboring context I had to take into consideration} when judging whether a user was \inlinequote{putting their own plan into action} or \inlinequote{confused and thinking through a problem}. In Task 3, P6 drew on preceding activity patterns to reason about how a realization occurred, using the ``repeated attempts'' pattern to assess whether the user \inlinequote{learned by trial and error, or by accident}.

\subsection{RQ2: Analytic Process and Strategies}
\begin{table*}[t]
\centering
\caption{\textbf{Alignment between participants' coded moments and audiovisual cues, by task and recording.} Vocal measures capture mean cue strength within coded speech, while action and temporal measures capture the proportion of coded spans overlapping those cues. Task 2 reports only vocal cues because action and temporal cues rarely coincided with realization moments identified by experts (four of the six types never did in Recording A), leaving too few cues to compare.}
\label{tab:cue-alignment}
\setlength{\tabcolsep}{3.8pt}
\begin{tabular}{llrrrrrr}
\toprule
\multirow{2}{*}{\textbf{Family}} & \multirow{2}{*}{\textbf{Cue}} & \multicolumn{3}{c}{\textbf{Recording A}} & \multicolumn{3}{c}{\textbf{Recording B}} \\
 & & \textbf{B / Q} & $\boldsymbol{\Delta}$ \textbf{[95\% CI]} & \textbf{p} & \textbf{B / Q} & $\boldsymbol{\Delta}$ \textbf{[95\% CI]} & \textbf{p} \\
\midrule
\multicolumn{8}{l}{\textbf{Task 1: Friction}} \\
\midrule
\multirow{3}{*}{Vocal} & Arousal & 11.62 / 10.71 & -0.92 [-5.12, 3.28] & .6401 & \underline{\textbf{21.93}} / \underline{\textbf{16.10}} & \underline{\textbf{-5.83}} [-11.59, -0.07] & \underline{\textbf{.0477}} \\
 & Valence & 38.52 / 37.05 & -1.47 [-13.00, 10.07] & .7850 & \underline{\textbf{60.38}} / \underline{\textbf{71.48}} & \underline{\textbf{11.10}} [3.11, 19.08] & \underline{\textbf{.0109}} \\
 & Assertiveness & 31.36 / 37.60 & 6.24 [-4.51, 16.99] & .2275 & 22.81 / 18.81 & -4.00 [-8.63, 0.62] & .0833 \\
\addlinespace[10pt]
\multirow{4}{*}{Action} & Repetition & 7.24 / 11.61 & 4.37 [-0.63, 9.36] & .0805 & 7.96 / 7.11 & -0.85 [-5.11, 3.41] & .6684 \\
 & Reversal & 6.36 / 4.94 & -1.42 [-6.53, 3.69] & .5539 & 2.48 / 3.25 & 0.77 [-1.99, 3.54] & .5507 \\
 & Abandonment & \underline{\textbf{5.29}} / \underline{\textbf{11.48}} & \underline{\textbf{6.19}} [0.26, 12.13] & \underline{\textbf{.0423}} & 3.67 / 3.13 & -0.54 [-3.62, 2.53] & .7040 \\
 & Idle & 1.28 / 2.43 & 1.15 [-0.48, 2.78] & .1483 & 1.00 / 0.70 & -0.30 [-1.24, 0.64] & .4989 \\
\addlinespace[10pt]
\multirow{2}{*}{Temporal} & Speech rate & 14.10 / 12.08 & -2.02 [-11.20, 7.16] & .6375 & 13.02 / 16.96 & 3.94 [-3.54, 11.42] & .2712 \\
 & Pause & \underline{\textbf{10.73}} / \underline{\textbf{23.16}} & \underline{\textbf{12.43}} [1.09, 23.77] & \underline{\textbf{.0344}} & 19.69 / 16.79 & -2.90 [-15.13, 9.33] & .6121 \\
\midrule
\multicolumn{8}{l}{\textbf{Task 2: Realization}} \\
\midrule
\multirow{3}{*}{Vocal} & Arousal & \underline{\textbf{20.10}} / \underline{\textbf{41.01}} & \underline{\textbf{19.76}} [0.24, 39.29] & \underline{\textbf{.0478}} & 17.66 / 18.19 & 1.02 [-15.37, 17.41] & .8926 \\
 & Valence & \underline{\textbf{21.50}} / \underline{\textbf{36.17}} & \underline{\textbf{13.64}} [1.96, 25.32] & \underline{\textbf{.0264}} & 34.90 / 31.74 & -1.65 [-24.08, 20.79] & .8733 \\
 & Assertiveness & 1.82 / 1.79 & -0.01 [-1.52, 1.50] & .9899 & 1.60 / 4.46 & 2.74 [-1.05, 6.53] & .1378 \\
\bottomrule
\end{tabular}
\par
\end{table*}

\subsubsection{Audiovisual Cues Guided Prospective Exploration}
During Task 1, participants navigated more actively with \qayak while auditing the initial friction pass, with mean seeks increasing from 26.6 in the baseline to 42.1 ($p = .028$; 11 of 13 participants increased). As Figure~\ref{fig:t1_seek} shows, participants more frequently departed from linear playback to inspect other parts of the recording.

Interviews show that cues helped participants triage which passages warranted closer inspection and which to skim past. P6 used vocal tone and energy to decide where to check the video: \inlinequote{I wanted to go to that point and see why this is orange, or why this is green.} Whereas they would ordinarily \inlinequote{go from top to the bottom once} in the baseline, \qayak led them to prioritize expressive passages and move faster through routine ones: \inlinequote{the parts where they didn't have any emotion, I skipped through them faster} [P6]. Temporal cues worked similarly: P1 used pause rows to judge when to \inlinequote{scroll through and fast-forward and see} what the user was clicking on or reading, since longer silences signaled unspoken activity that required them to \inlinequote{pay closer attention to it} [P1].

To see whether these exploration strategies shaped where participants coded, we measured alignment between their friction codes and the underlying audiovisual cues (Table~\ref{tab:cue-alignment}). In Recording B, friction codes under \qayak{} aligned with stronger valence, rising from 60.38 to 71.48 ($p = .0109$), and lower arousal, falling from 21.93 to 16.10 ($p = .0477$). No vocal differences appeared in Recording A, where the user verbalized challenges directly; Recording B's sparser speech and more negative delivery made vocal cues more informative (Table~\ref{tab:study_material}).

Action and temporal cues followed a different pattern. In Recording A, \qayak{} increased pause coverage within friction codes from 10.73\% to 23.16\% ($p = .0344$) and abandonment coverage from 5.29\% to 11.48\% ($p = .0423$). With few long pauses in Recording A, prolonged silence stood out against the user's steady speech: because the user was \inlinequote{quite chatty}, a long pause prompted P12 to wonder \inlinequote{what's going on?}

Code alignment did not shift significantly for assertiveness or speech rate, yet interviews show that some participants still drew on both cues. P4 found that the lighter letterforms made hesitant passages easier to notice, helping separate \inlinequote{semantically meaningful} utterances from \inlinequote{signals of, like, hesitation or struggling}, while P5 valued \inlinequote{the pacing, rhythm} alongside the voice underline because they \inlinequote{could see the changes quickly}.
\subsubsection{Audiovisual Cues Supported Retrospective Retrieval}
\label{sec:rq2-retrospective}
\begin{figure*}[t]
    \centering
    \includegraphics[width=1\linewidth]{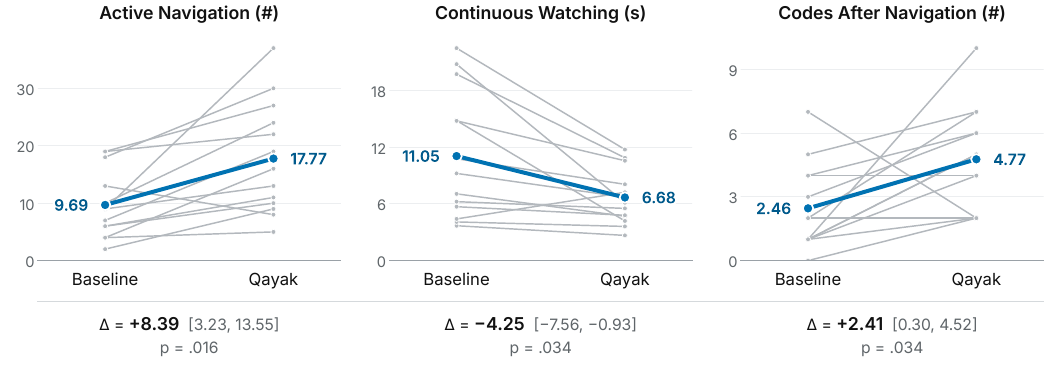}
    \caption{\textbf{Navigation and viewing behavior during Task 2 (n = 13).} Gray lines show individual participants and blue lines show condition means. $\Delta$ is the model-adjusted \qayak minus Baseline difference with 95\% CI. p-values are Holm-adjusted.}
    \label{fig:t2_seq}
    \Description{Three line charts comparing each participant's behavior with the baseline and with Qayak. On average, active navigation rises from 9.69 to 17.77, continuous watching falls from 11.05 to 6.68 seconds, and codes made after navigation rise from 2.46 to 4.77.}
\end{figure*}

Whereas Task 1 required broad triage during initial review, Task 2 simulated iterative re-coding, where researchers return to familiar data to locate realization moments within five minutes (C2). As shown in Figure~\ref{fig:t2_seq}, participants using \qayak navigated nearly twice as actively as in the baseline (17.77 vs.\ 9.69, $p = .016$) and watched the recording in shorter continuous spans (6.68\,s vs.\ 11.05\,s, $p = .034$). This targeted exploration also led to more successful retrieval, with participants coding nearly twice as many realization moments immediately following navigation (4.77 vs.\ 2.46, $p = .034$).

In the baseline, participants felt \inlinequote{kind of lost} [P7] and unsure \inlinequote{where to revisit} [P1], leading 9 of 14 to rewatch the recording sequentially from the beginning. With \qayak, participants instead formed hypotheses about what a realization might look like and used cues as landmarks to jump to promising places and briefly verify them. Four participants looked for transitions from difficulty to success: P1 recognized \inlinequote{a rather clear pattern} in which realization moments often occurred when \inlinequote{the green (underline) preceded by indicators of confusion}, and P10 and P12 similarly searched for shifts from negative to positive sentiment. Another four treated strongly positive and \inlinequote{more intense and high energy reactions} [P8] as signs of potential \inlinequote{aha moments} [P6], while two inspected segments following apparent struggles to see whether users had \inlinequote{worked it out} [P11] without verbalizing it.

\subsubsection{Did Audiovisual Cues Bias Coding?}
\label{sec:cue-bias}
Highlighting specific audiovisual signals carries the risk of biasing researchers' attention and compromising their independent judgment (DG2). Yet we found no evidence of such bias in participants' interaction logs or codes (Table~\ref{tab:cue-bias}). First, cues did not replace video inspection: participants continued to watch the corresponding video segment before nearly 90\% of their codes with \qayak, and in fact checked the recording \emph{more} often than in the baseline in Task 1 (89.9\% vs.\ 79.0\%, $p = .0296$). Second, cues did not prompt participants to code irrelevant moments simply because a mark was shown: false positives on cued spans were no higher with \qayak than with the baseline in either task ($p = .6968$ and $p = .3720$). Third, cues did not draw attention away from unmarked relevant segments: participants coded a similar number of uncued friction moments in Task 1 ($p = .5675$) and identified significantly \emph{more} uncued realization moments in Task 2 with \qayak (2.8 vs.\ 1.5, $p = .0106$). Rather than substituting for researcher judgment, cues served as prompts for closer inspection.

\begin{table*}[t]
  \centering
  \caption{\textbf{Indicators of over-reliance on audiovisual cues.} We examine three indicators of whether visual cues biased participants' coding behavior. \textbf{\textit{Codes preceded by playback}} is the percentage of coded spans where participants played at least half of the passage beforehand, testing whether cues led participants to code without checking the recording. \textbf{\textit{False positives on spans with cues}} counts codes overlapping audiovisual cues where experts identified no relevant moment, assessing whether cues prompted unsupported coding. \textbf{\textit{Codes on spans without cues}} is the number of codes where more than half of the span contained no cues, testing whether cues drew attention away from passages without cues. Values show per-participant means for Baseline (B) and \qayak (Q), with adjusted within-participant differences ($\Delta = \text{\qayak} - \text{Baseline}$; 95\% CIs) and two-sided $p$-values.}
  \label{tab:cue-bias}
  \small
  \begin{tabular}{l r r r r r r}
    \toprule
    & \multicolumn{3}{c}{\textbf{Task 1: Friction}} & \multicolumn{3}{c}{\textbf{Task 2: Realization}} \\
    \cmidrule(lr){2-4} \cmidrule(lr){5-7}
    \textbf{Indicator} & \textbf{B / Q} & $\mathbf{\Delta}$ \textbf{[95\% CI]} & $\boldsymbol{p}$ & \textbf{B / Q} & $\mathbf{\Delta}$ \textbf{[95\% CI]} & $\boldsymbol{p}$ \\
    \midrule
    Codes preceded by playback (\%) & 79.0 / 89.9 & \textbf{+10.6 [1.3, 19.9]} & \textbf{.0296} & 90.1 / 86.8 & $-$4.0 [$-$10.3, 2.3] & .1876 \\
    False positives on spans with cues (\#) & 2.2 / 2.0 & $-$0.2 [$-$1.4, 1.0] & .6968 & 2.2 / 1.8 & $-$0.4 [$-$1.4, 0.6] & .3720 \\
    Codes on spans without cues (\#) & 3.9 / 3.3 & $-$0.6 [$-$3.0, 1.8] & .5675 & 1.5 / 2.8 & \textbf{+1.1 [0.3, 1.9]} & \textbf{.0106} \\
    \bottomrule
  \end{tabular}
\end{table*}

\subsection{RQ3: Additional Benefits and Limitations}

\subsubsection{Cognitive Effort and Sustained Attention}
NASA-TLX ratings (Table~\ref{tab:tlx}) did not differ significantly between conditions on any subscale. Nevertheless, three participants reported higher mental demand with \qayak. P13 found \inlinequote{too much information to take in}, P5 was sometimes unsure \inlinequote{which information source I should prioritize because they are both useful}, and P11 felt that some cues drew unnecessary attention to routine activities, creating \inlinequote{extra noise that you have to sift through}.

\begin{table}[t]
\centering
\caption{\textbf{NASA-TLX workload ratings} ($N = 14$). Means on a 0--10 scale. $\Delta$ is the adjusted \qayak minus Baseline difference with a 95\% confidence interval. No subscale differed significantly.}
\label{tab:tlx}
\small
\begin{tabular*}{\columnwidth}{@{\extracolsep{\fill}}lrrr@{\hspace{3pt}}lr@{}}
\toprule
Subscale & Baseline & \qayak & \multicolumn{2}{c}{$\Delta$ [95\% CI]} & $p$ \\
\midrule
Mental demand   & 5.5 & 5.1 & $-0.36$ & {\footnotesize$[-1.77, 1.06]$} & .589 \\
Physical demand & 2.5 & 2.6 & $+0.07$ & {\footnotesize$[-0.78, 0.92]$} & .856 \\
Temporal demand & 4.4 & 3.5 & $-0.86$ & {\footnotesize$[-2.02, 0.31]$} & .133 \\
Performance     & 6.0 & 6.8 & $+0.79$ & {\footnotesize$[-0.33, 1.90]$} & .149 \\
Effort          & 5.6 & 5.1 & $-0.50$ & {\footnotesize$[-2.01, 1.01]$} & .482 \\
Frustration     & 3.1 & 2.6 & $-0.50$ & {\footnotesize$[-1.92, 0.92]$} & .454 \\
\bottomrule
\end{tabular*}
\end{table}

Yet this additional effort could also be worthwhile. P5 felt that carefully considering how cues shaped their reasoning \inlinequote{strengthened the judgment I made}. P1 and P6 similarly acknowledged that richer evidence made coding more demanding, but also more rewarding. As one explained, \inlinequote{I'm juggling information that I actually need to make these codes}. Beyond coding decisions, cues also helped sustain attention during lengthy reviews. P1 felt less \inlinequote{cynical and tired}, P12 noted that long pauses could draw attention back when conventional video coding made it \inlinequote{easy to switch off}, and P9 found that chapters helped \inlinequote{split this long conversation} and \inlinequote{focus more on the coding}. Together, these accounts suggest that while \qayak did not necessarily make analysis cognitively easier, the additional effort could support more deliberate judgments and sustained engagement with the data.

\subsubsection{Learning and Adapting \qayak to Established Analytic Practices}

Using \qayak required participants to incorporate unfamiliar forms of evidence into established ways of working. P13 noted that experienced researchers may be reluctant to adopt new tools when their existing routines already \inlinequote{work really well for them} and operate largely \inlinequote{on autopilot}, leaving little incentive to change. Even those willing to adapt needed time to discover how the cues could support their analysis. P11 initially defaulted to watching and annotating the recording linearly, making little use of the cues, while P6 began with vocal cues before gradually learning when activity cues were useful. P4 likewise needed time to \inlinequote{onboard and get used to it}, but felt comfortable with the interface by the end. P3 described a \inlinequote{steep learning curve} of experimenting with different features \inlinequote{for each data and each research question} and retaining those that proved useful. Thus, learning \qayak involved not only understanding its cues, but also discovering how to use them strategically within one's own analytic practice.

\section{Discussion}

\subsection{Rethinking AI's Role: Surfacing Evidence while Leaving Interpretation to Researchers}
\label{sec:discussion-evidence}
The role of generative AI in qualitative research remains contested, particularly around what can be delegated without compromising rigor and reflexivity~\cite{braunclarke2019reflexive}. While some scholars reject AI involvement in interpretive work~\cite{jowsey2026reject}, others argue that AI can support analysis as long as researchers retain responsibility for their interpretations~\cite{ibrahim2026reflexive}. Much of this debate concerns systems that propose codes, concepts, or themes on researchers' behalf~\cite{gao2024collabcoder}. Prior work has raised concerns that such assistance may erode researchers' interpretive agency~\cite{feuston2021tools}, leave less room for serendipity~\cite{jiang2021serendipity}, constrain emerging insights~\cite{schroeder2025llmqual}, and narrow creative exploration~\cite{creativitytosem}. Our participants shared similar concerns. P13 felt personally \inlinequote{responsible for reflecting correctly what the data says, and I don't trust a machine to do that}, while P12 preferred to develop an independent interpretation before consulting either another researcher or an AI.

\qayak explores a different division of responsibility between AI and researchers. Building on the distinction between \emph{detectables} and \emph{inspectables}~\cite{subramanian2021detectables}, \qayak uses AI to surface vocal delivery, pauses, and onscreen activity, which helps researchers find potentially relevant moments and understand their context, but it does not propose what those moments mean. P1 noted that \qayak \inlinequote{doesn't really interfere with the labeling process, it just kind of enriches it}. Similarly, P11 \inlinequote{mainly just used it as sort of a cue for what areas to look at, and then made my own decision}, while P12 emphasized that \inlinequote{ultimately, I'm the final decision maker on what to code}.

Participants drew this boundary explicitly when contrasting \qayak with the AI-generated codes they audited in Task~1. P12 was \inlinequote{comfortable with AI giving me signals} that \inlinequote{supplement[ed] my own thinking of what to look for}, but \inlinequote{not comfortable with it giving its own qualitative coding judgement}. Similarly, P14 found the tone and activity descriptions more reliable than the generated codes, calling perceptual extraction \inlinequote{a better skill that AI has compared to making labels themselves}.

Together, these accounts suggest that how much interpretation an AI system takes on matters as much as whether AI is used at all. Rather than rejecting AI outright or delegating sensemaking to models, a middle ground is to use AI to surface evidence while leaving interpretation to researchers. Such cues still shape where researchers look, but staying close to observable evidence reduces the risk of preempting their own judgment. Given their potential influence on researchers' attention, AI-generated cues should remain open to scrutiny.

\subsection{Design Implications}

\subsubsection{Making Multimodal Context Skimmable}
Transcripts are efficient not only because they are searchable, but also because their spatial layout lets readers take in surrounding context at a glance. Audiovisual recordings make this harder: speech delivery and onscreen actions unfold over time, and a single video frame reveals little about the events that led up to it. \qayak explores how the temporal richness of audiovisual recordings can be brought into the spatial structure of text. Instead of presenting audiovisual cues as separate streams of information, \qayak anchors paralinguistic cues directly to spoken words while translating sequences of onscreen activity into persistent, scannable visual representations. Externalizing transient events into persistent spatial forms allows researchers to scan \emph{trajectories}, such as how a struggle built up or resolved, rather than isolated points in time. Extending this approach beyond screen recordings, for example to physical tasks or group collaboration, would require summarizing spatial and interpersonal context (e.g., who a speaker addressed) in forms that remain linked to the footage.

\subsubsection{Decoupling Visual Salience from Signal Intensity}
Visual encodings often give stronger signals greater visual prominence: louder, faster, or denser activity is represented by thicker, darker, or larger marks. This convention fits qualitative analysis poorly. Subdued delivery, pauses, and inactivity can be just as informative as bursts of emotion or rapid clicking, yet magnitude-driven encodings can make these quieter states faint and easy to overlook. P3 raised this concern even for \qayak, worrying about overlooking \inlinequote{someone who's not very expressive}. What makes a cue noteworthy also depends on its context rather than its absolute magnitude. A long pause stood out against an otherwise talkative speaker [P12], while pauses could accompany either routine exploration or genuine difficulty [P8]. Our findings suggest three ways to decouple visual prominence from signal intensity. First, quiet or inactive states can be given distinct visual forms, such as dedicated pause rows and dashed underlines, rather than simply fainter marks. Second, signals can be normalized against each speaker's or session's typical behavior. Third, passages without cues should remain just as easy to read and inspect as those with cues.

\subsection[Limitations and Future Work]{Limitations and Future Work}
\label{sec:limitation}
First, we evaluated \qayak on two think-aloud recordings, both showing novices using Photoshop. We used a controlled comparison to better isolate \qayak's effects from differences between recordings, e.g., the number of friction and realization moments. However, with only two recordings, our findings may not generalize to other study contexts. Participants also analyzed sessions they had not collected themselves, whereas firsthand familiarity could influence how they use \qayak. Nevertheless, formative study experts reported repeatedly rewatching even their own recordings (Section~\ref{sec:challenge}), suggesting that the challenges \qayak targets are not specific to third-party data.

Second, our evaluation primarily reflects codebook-based analysis. Tasks 1 and 2 used predefined codes and were evaluated against expert references. Task 3 involved inductive coding, but we found no significant differences in open-code quality. Although \qayak is not designed around a specific qualitative method (Section~\ref{sec:qayak}), whether its benefits extend to reflexive approaches~\cite{braun2022conceptual} or other qualitative methods remains to be tested.

Third, participants worked under time limits rather than at their own pace. Although they still found fewer realization moments with the baseline than with \qayak even with more time in Task~3 (Section~\ref{sec:retrieval}), how researchers would use \qayak in longer, self-paced analyses remains to be studied.

Finally, some of \qayak's cues rely on model estimates rather than direct measurements. Word timing, pauses, and speech rate are measured directly, whereas vocal energy, tone, and assertiveness are estimated by a speech emotion model, and action descriptions, behavioral patterns, and chapters by a multimodal language model. While our technical evaluation (Appendix~\ref{app:techeval}) shows that these models performed comparably to human raters, they still made errors, e.g., flagging ordinary behavior as a noteworthy pattern. Moreover, we evaluated them only on the two study recordings, so how well they generalize to other study contexts and speakers remains to be tested.

Addressing these limitations calls for a longer field deployment in which researchers use \qayak on their own recordings, with their own methods and at their own pace. This would help establish how \qayak fits into everyday analytic practice across different study contexts and whether its benefits extend beyond usability analysis to qualitative research more broadly.

\section{Conclusion}
Qualitative researchers need both the richness of audiovisual recordings and the flexibility of text to build well-grounded interpretations of their data. \qayak combines their respective strengths by visually encoding audiovisual context within the transcript. Our evaluation showed that \qayak helped researchers recognize noteworthy moments prospectively, retrieve relevant evidence retrospectively, and reconstruct context across time and modalities. Ultimately, \qayak illustrates a complementary role for computational assistance in qualitative analysis: making fleeting audiovisual evidence more accessible while leaving researchers to determine what it means.

\begin{acks}
\end{acks}

\bibliographystyle{ACM-Reference-Format}
\bibliography{references}

\appendix

\section{Formative Study Design Probe}
\label{app:probe}
To help experts reflect concretely on which audiovisual cues would support their analysis, we built an interactive design probe that presented sample vocal and behavioral cues inline with the transcript of a think-aloud screen recording. Experts explored the probe to assess how useful each presented cue was and to suggest other cues they envisioned. We revised the probe after the first four interviews based on early feedback (Figure~\ref{fig:probe}). The full interview script is included in the supplementary material.

The initial probe (Figure~\ref{fig:probe-initial}) visualized speech volume as a waveform and pitch changes as arrows, alongside descriptions of every on-screen action. Experts liked the idea of seeing these signals inline, but found volume and pitch hard to interpret, describing them as too ``messy'' [F2] and ``low-level'' [F3]. They suggested conveying higher-level qualities such as emotion or sentiment instead. In response, we replaced volume and pitch with vocal arousal and valence estimated by a speech emotion recognition model (Figure~\ref{fig:probe-revised}). We kept the on-screen action descriptions but explicitly asked experts which types of actions would be most useful to capture.

\begin{figure*}[t]
  \centering
  \begin{subfigure}[t]{0.48\linewidth}
    \vspace{0pt}
    \centering
    \includegraphics[width=\linewidth]{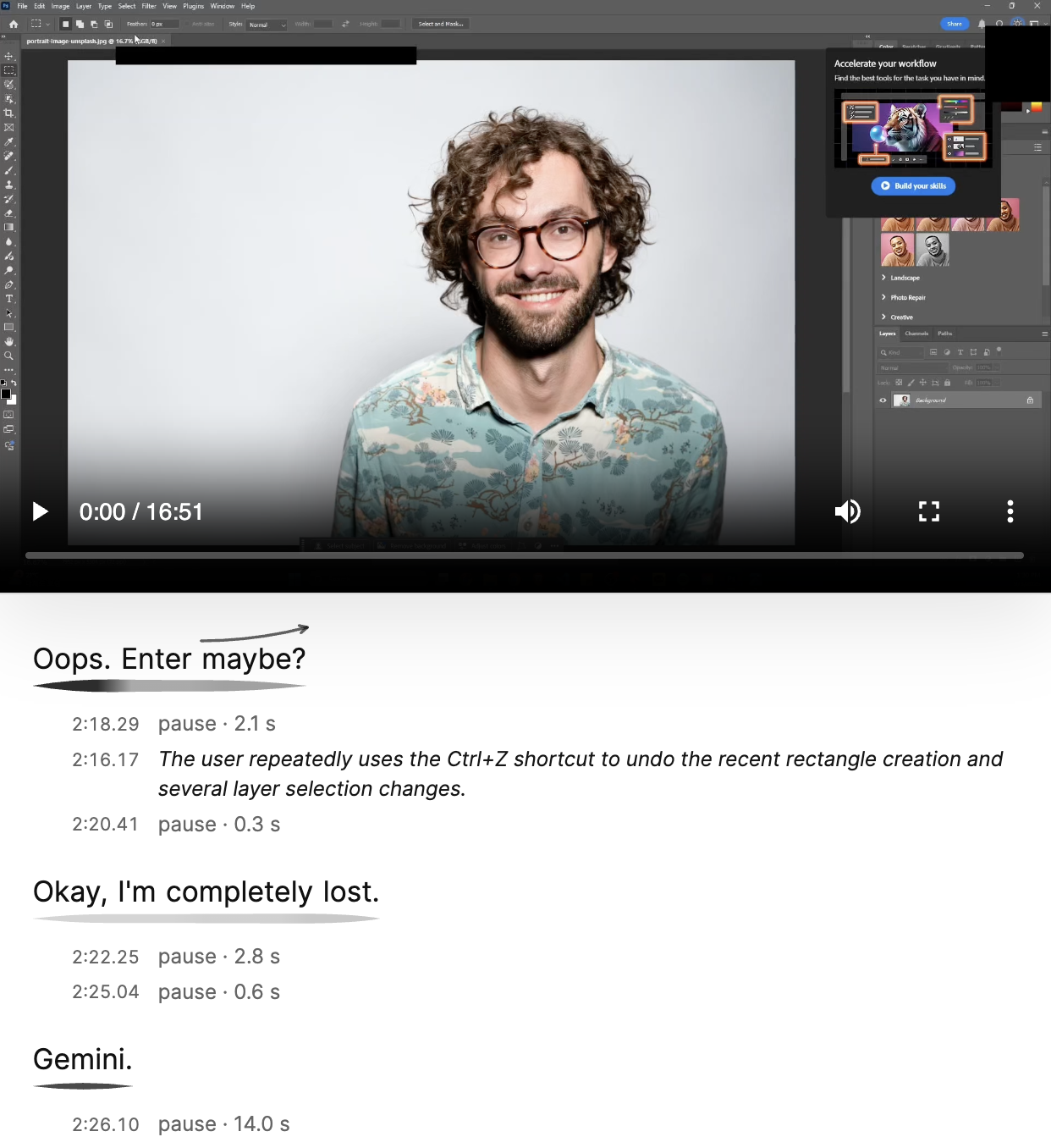}
    \caption{Initial version (shown to F1--F4), showing speech volume, pitch changes, and descriptions of on-screen actions.}
    \label{fig:probe-initial}
  \end{subfigure}%
  \hfill
  \begin{subfigure}[t]{0.48\linewidth}
    \vspace{0pt}
    \centering
    \includegraphics[width=\linewidth]{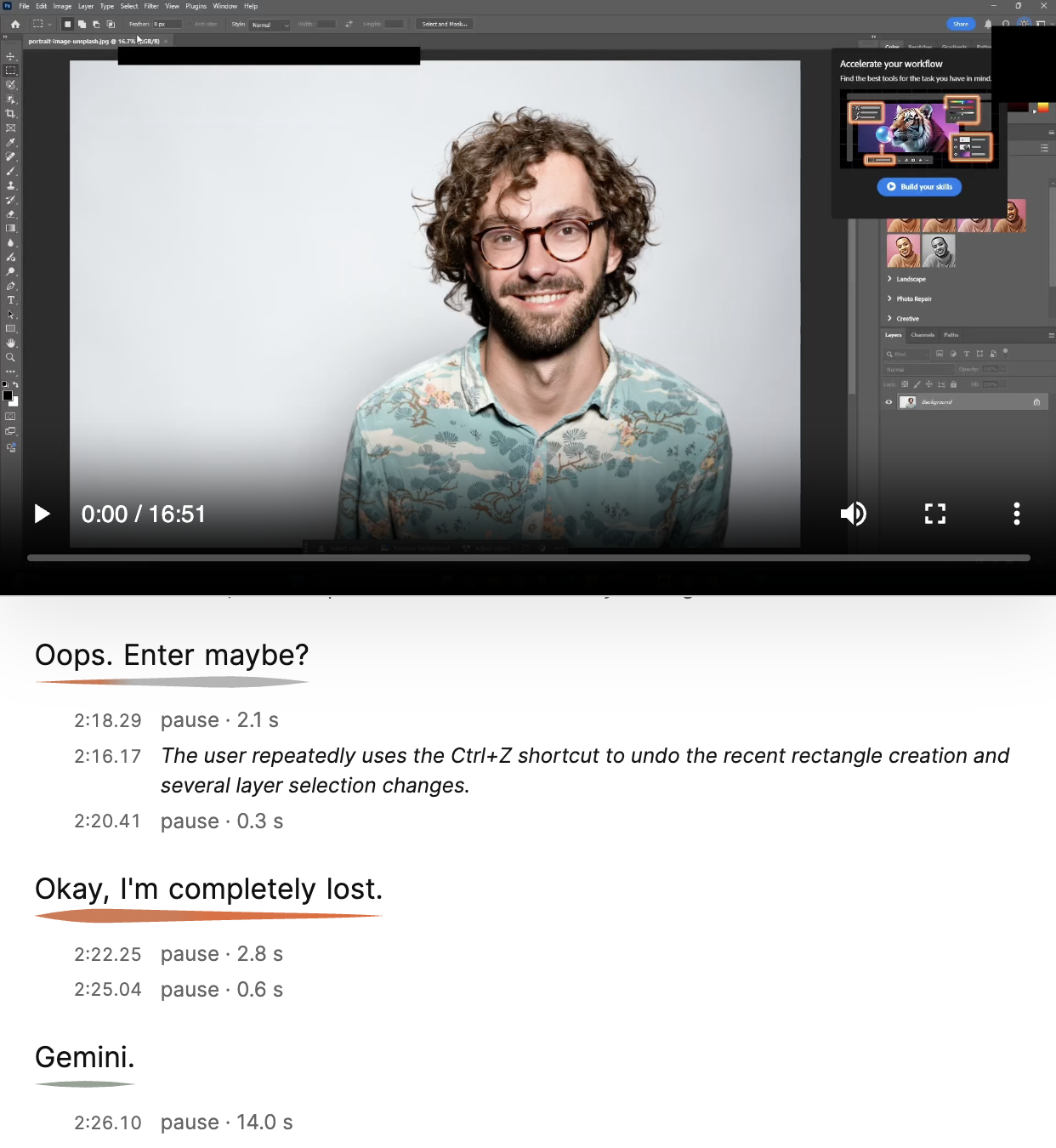}
    \caption{Revised version (shown to F5--F8), replacing volume and pitch with vocal arousal and valence while retaining on-screen action descriptions.}
    \label{fig:probe-revised}
  \end{subfigure}
  \caption{Two iterations of the design probe used in the formative interviews to explore which vocal and behavioral signals could support qualitative analysis.}
  \label{fig:probe}
  \Description{Two screenshots of the design probe, each with a video player above a short transcript that lists pauses and a description of on-screen actions. In the initial version, a waveform under each line shows volume and an arrow shows a pitch change. In the revised version, colored underlines show vocal arousal and valence instead.}
\end{figure*}

\section{Survey Recruitment and Respondents}
\label{app:survey}

We recruited survey respondents by posting a recruitment flyer in professional UX research communities, such as the Mixed Methods Slack community\footnote{\url{https://www.mixed-methods.org/}}, and on university mailing lists for design and UX groups, directly contacting UX researchers on LinkedIn, and using convenience and snowball sampling. Respondents were eligible if they had experience analyzing qualitative data and each received a \$5 Amazon gift card. The full survey instrument, including all items and answer options, is provided in the supplementary material. Table~\ref{tab:survey-background} summarizes the background of the 36 respondents, including their roles, experience with qualitative analysis, types of data analyzed, and tools used.

\section{User Study Participants}
\label{app:participants}

Table~\ref{tab:participants} summarizes the background of the 14 researchers who took part in the user study, including their position, research area, years of experience, thematic analysis approaches~\cite{braun2022conceptual}, and prior experience with Photoshop.

\begin{table*}[t]
  \centering
  \small
  \caption{Background of the formative survey respondents ($N = 36$). Multi-select items sum to more than 36.}
  \label{tab:survey-background}
  \begin{minipage}[t]{0.48\textwidth}
    \centering
    \begin{tabular*}{\linewidth}{@{\extracolsep{\fill}}llrr@{}}
      \toprule
      Characteristic & & $n$ & \% \\
      \midrule
      Current role
        & Undergraduate student &  9 & 25.0 \\
        & Master's student      &  8 & 22.2 \\
        & PhD student           &  9 & 25.0 \\
        & Faculty member        &  3 &  8.3 \\
        & Industry professional &  7 & 19.4 \\
      \midrule
      Qualitative analysis
        & Introductory &  4 & 11.1 \\
      \quad experience
        & Basic        &  9 & 25.0 \\
        & Moderate     & 15 & 41.7 \\
        & Substantial  &  8 & 22.2 \\
      \midrule
      Revisits the original
        & Almost always &  2 &  5.6 \\
      \quad audio/video
        & Often         & 15 & 41.7 \\
        & Sometimes     & 15 & 41.7 \\
        & Rarely        &  4 & 11.1 \\
      \bottomrule
    \end{tabular*}
  \end{minipage}%
  \hfill
  \begin{minipage}[t]{0.48\textwidth}
    \centering
    \begin{tabular*}{\linewidth}{@{\extracolsep{\fill}}llrr@{}}
      \toprule
      Characteristic & & $n$ & \% \\
      \midrule
      Data analyzed
        & Think-aloud sessions          & 26 & 72.2 \\
      \quad (multi-select)
        & Usability tests               & 26 & 72.2 \\
        & Interviews                    & 18 & 50.0 \\
        & Focus groups                  & 18 & 50.0 \\
        & Field observations            &  9 & 25.0 \\
      \midrule
      Tools used
        & QDA software (e.g., NVivo)    & 26 & 72.2 \\
      \quad (multi-select)
        & Spreadsheets                  & 20 & 55.6 \\
        & Video analysis (e.g., ELAN)   & 16 & 44.4 \\
        & Custom tools or scripts       & 10 & 27.8 \\
        & Other (Dedoose)               &  1 &  2.8 \\
      \bottomrule
    \end{tabular*}
  \end{minipage}
\end{table*}
\begin{table*}[t]
\centering
\small
\caption{Demographics and analysis practices of the usability study participants.}
\label{tab:participants}
\begingroup
\setlength{\tabcolsep}{3pt}
\renewcommand{\arraystretch}{1.2}
\newcommand{\tused}{\checkmark}

\begin{tabular*}{\textwidth}{
  @{\extracolsep{\fill}}
  l l l c c c c l
  @{}
}
\toprule
 & & & &
 \multicolumn{3}{c}{TA Approaches~\cite{braun2022conceptual}}
 & \\
\cmidrule(lr){5-7}
\textbf{ID} &
\textbf{Position} &
\textbf{Research Area} &
\textbf{YoE} &
\textbf{Reflexive} &
\textbf{Codebook} &
\textbf{Reliability} &
\textbf{Photoshop Exp.} \\
\midrule
P1  & PhD Candidate   & CS Education            & 6--10 &        & \tused & \tused & Once or twice \\
P2  & PhD Student     & Inclusive Design        & 3--5  &        & \tused & \tused & Once or twice \\
P3  & PhD Candidate   & Human-AI Interaction    & 3--5  &        & \tused & \tused & Once or twice \\
P4  & PhD Student     & Human-AI Interaction    & 3--5  & \tused & \tused & \tused & Once or twice \\
P5  & PhD Student     & Software Engineering    & $<$1  &        & \tused &        & Once or twice \\
P6  & PhD Candidate   & Cognitive Computing     & 3--5  &        & \tused & \tused & Occasional \\
P7  & PhD Candidate   & Software Engineering    & 3--5  &        & \tused & \tused & Once or twice \\
P8  & Asst. Professor & Human-AI Interaction    & 6--10 & \tused & \tused & \tused & Occasional \\
P9  & PhD Student     & Software Engineering    & $<$1  &        & \tused &        & Never \\
P10 & PhD Student     & Human-AI Interaction    & 3--5  &        & \tused & \tused & Never \\
P11 & PhD Graduate    & Human-Robot Interaction & 3--5  &        & \tused & \tused & Never \\
P12 & Lecturer        & Software Engineering    & 3--5  & \tused & \tused & \tused & Once or twice \\
P13 & PhD Student     & Accessibility           & 3--5  & \tused & \tused &        & Once or twice \\
P14 & PhD Candidate   & Human-Robot Interaction & 3--5  &        &        & \tused & Once or twice \\
\bottomrule
\end{tabular*}

\vspace{4pt}
\par
\raggedright\footnotesize
\textit{YoE:} years of experience with qualitative analysis.
\textit{Reliability:} coding reliability TA.
\par
\endgroup
\end{table*}

\section{Technical Evaluation}
\label{app:techeval}

Some of \qayak's cues are measured: word timing, pauses, and speech rate come directly from the aligned audio. The rest are model estimates: vocal signals, descriptions of onscreen actions, behavioral patterns, and chapters (Appendix~\ref{app:imp}). This appendix evaluates the estimates. Because people often disagree about how someone sounds or when a new stage of a task begins, we compare \qayak's agreement with human raters to the raters' agreement with each other~\cite{Wagner2022DawnOT,shou2021gebd}.

Overall, \qayak agreed with the raters about as well as they agreed with one another (Table~\ref{tab:techeval}). Its exact assertiveness scores were the least certain, though the mark it shows for hesitant speech mostly matched what raters heard. For behavioral patterns, \qayak leaned toward flagging too much rather than missing something.

\subsection{Method}

We used the two recordings from our user study (Recordings~A and~B from GUIDE~\cite{yang2026guide}). One author and four external students served as raters. Three of them judged each item independently, without seeing \qayak's vocal scores, pattern labels, or chapter breaks.

\textbf{Vocal signals.} Raters listened to 160 short excerpts and scored tone (valence, 60 excerpts) from $-7$ to $+7$, or vocal energy (arousal, 60) or assertiveness (dominance, 40) from 1 to 7. Each set mixed excerpts that departed clearly from the speaker's baseline with excerpts close to it.

\textbf{Onscreen actions.} Raters watched 129 interaction spans: all 49 spans in ten random 30-second clips, plus the 80 spans outside those clips that \qayak had flagged, that is, labeled as anything other than \textit{regular}. They labeled each span as \textit{regular}, \textit{repetition}, \textit{reversal}, \textit{abandonment}, or \textit{idle}, and judged whether \qayak's description of it was accurate. In the random clips, they also marked any action \qayak had missed.

\textbf{Chapters.} Raters watched both recordings in full and placed a break wherever the user moved to a new stage of the task. Two breaks matched if they fell within 10~seconds of each other.

\textbf{Analysis.} We measured agreement with Spearman's $\rho$ for vocal scores, Cohen's $\kappa$ for pattern labels, and F1 for chapter breaks. For each cue, we computed the mean agreement between pairs of raters, the mean agreement between \qayak and each rater, and the difference between the two. If \qayak were as reliable as another rater, the difference would be near zero or positive. We report 95\% bootstrap confidence intervals (10,000 resamples of the excerpts, spans, or one-minute segments), which reflect variation across items but not across raters. Intervals for proportions are Wilson intervals. Because one rater is an author, we also repeated the analysis with the external raters only.

\begin{table*}[t]
\centering
\caption{\textbf{Agreement between \qayak and human raters.} \emph{Raters} is the mean agreement between pairs of raters, and \emph{\qayak} is its mean agreement with each rater. \emph{Difference} is \qayak minus raters, computed before rounding, with a 95\% confidence interval; positive values mean that \qayak agreed with the raters more than they agreed with each other. The right half leaves out the rater who is an author.}
\label{tab:techeval}
\small
\begin{tabular*}{\textwidth}{@{\extracolsep{\fill}}lcccccc@{}}
\toprule
 & \multicolumn{3}{c}{All raters} & \multicolumn{3}{c}{External raters only} \\
\cmidrule(lr){2-4} \cmidrule(l){5-7}
Cue (measure) & Raters & \qayak & Difference & Raters & \qayak & Difference \\
\midrule
Tone (Spearman's $\rho$) & .71 & .70 & $-.01$ {\footnotesize[$-.10$, .09]} & .64 & .61 & $-.03$ {\footnotesize[$-.20$, .13]} \\
Vocal energy ($\rho$) & .50 & .60 & $+.10$ {\footnotesize[$-.01$, .21]} & .40 & .62 & $+.22$ {\footnotesize[.06, .39]} \\
Assertiveness ($\rho$) & .58 & .48 & $-.09$ {\footnotesize[$-.28$, .07]} & .37 & .47 & $+.10$ {\footnotesize[$-.14$, .34]} \\
Behavioral patterns (Cohen's $\kappa$) & .29 & .49 & $+.19$ {\footnotesize[.13, .25]} & .18 & .37 & $+.19$ {\footnotesize[.11, .27]} \\
Chapter breaks (F1) & .51 & .63 & $+.12$ {\footnotesize[.04, .20]} & .57 & .58 & $+.01$ {\footnotesize[$-.13$, .15]} \\
\bottomrule
\end{tabular*}
\end{table*}

\subsection{Results}

\textbf{Vocal signals.} For tone and vocal energy, \qayak's scores tracked the raters' about as closely as the raters' scores tracked each other's. When \qayak marked a strong positive or negative tone, the raters' average score pointed in the same direction for 38 of 40 excerpts (95\%, CI [83, 99]). Assertiveness was less certain: \qayak agreed with the raters somewhat less than they agreed with each other (difference $-.09$, CI [$-.28$, $.07$]), but somewhat more when only external raters were counted ($+.10$, CI [$-.14$, $.34$]). It tracked the raters in Recording~A ($\rho = .63$, CI [$.34$, $.77$]) but not reliably in Recording~B ($\rho = .20$, CI [$-.20$, $.50$]). However, \qayak shows assertiveness only as an on-or-off mark. When we compared speech it marked as hesitant with ordinary speech, raters heard the marked speech as less assertive 84\% of the time (CI [70, 95]): 92\% in Recording~A and 73\% in Recording~B, where the evidence is weaker. So the mark that researchers see held up better than the exact scores behind it.

\textbf{Descriptions.} A majority of raters judged 119 of the 129 descriptions accurate (92\%, CI [86, 96]), and they found only one missed action in the five minutes of random clips. Of the ten inaccurate descriptions, five covered an action that the user then reversed.

\textbf{Behavioral patterns.} Pattern labels were difficult even for people, who agreed with each other less ($\kappa = .29$) than with \qayak ($\kappa = .49$). The same held in the random clips alone ($.22$ vs.\ $.46$), confirming that this advantage was not an artifact of oversampling flagged spans. \qayak's errors went in one direction. In the random clips, a majority considered all 28 unflagged spans \textit{regular}, so \qayak missed no pattern that most raters saw, although with so few spans, up to 12\% of unflagged spans could still contain one. Across all 101 flagged spans (21 in the random clips and 80 outside), a majority agreed on a label for 81 spans, upholding 58 of those flags (72\%, CI [61, 80]); for all but one, the majority chose the same label as \qayak. They considered the other 23 \textit{regular}, most often where \qayak had marked \textit{abandonment} or \textit{reversal}. On the remaining 20 flagged spans, all three raters chose different labels.

\textbf{Chapters.} \qayak's breaks matched the raters' (F1 $= .63$) better than the raters' breaks matched each other's ($.51$), and far better than the same number of breaks placed at random ($.22$; permutation test, $p < .001$). It found 16 of the 21 breaks that at least two raters marked. Recording~B was harder than Recording~A for both the raters ($.37$ vs.\ $.65$) and \qayak ($.50$ vs.\ $.75$). Raters also worked at different levels of detail, dividing a recording into anywhere from 7 to 20 chapters; \qayak produced 12 and 9.

\textbf{Robustness across raters.} Without the author's ratings, the main result held: for every cue, \qayak's agreement with the external raters was close to or above their agreement with each other, though with fewer raters the intervals are wider. Leaving out each of the other raters in turn gave the same picture: \qayak stayed above the raters for patterns and chapters and close to or above them for tone and energy, while assertiveness depended most on which raters were included.

\subsection{Display Parameters}
\label{app:params}

Two thresholds determine how much of the transcript is marked. We set them through iterative design to keep notable moments visible without cluttering the page (DG4).

\textbf{Vocal cues ($|z| \ge 1.5$).} Tone and low assertiveness are marked when they depart from the speaker's own baseline by at least 1.5 robust standard deviations. At this value, 36\% of words in Recording~A and 48\% in Recording~B carry a tone color, which leaves more than half of each transcript neutral.

\textbf{Pause rows (5 seconds).} Silences longer than about one second are already notable in conversation~\cite{jefferson1989silence}, but giving each one a row would add about seven rows per minute. A five-second limit adds two per minute, and these rows still cover 59\% of the silence between sentences. In 60 of these 61 silences, the user was still acting onscreen, which a plain transcript would not show.

\subsection{Implications and Limitations}

\qayak's estimates are useful for directing attention to audiovisual evidence, but they are not definitive annotations. Descriptions were accurate enough to skim by. Pattern flags were less reliable: \qayak sometimes flagged ordinary activity, most often as \textit{reversal} or \textit{abandonment}, so researchers should check a flagged moment against the recording before interpreting or coding it. Flagging too much is the safer error for a tool that directs attention: a false alarm costs a quick look at the recording, whereas a missed pattern may never be noticed. This is why \qayak links every cue to the moment it describes.

The main limit is scope: both recordings show novices thinking aloud in Photoshop, so accuracy may differ for other software, tasks, or speakers.

\section{\qayak Implementation}
\label{app:imp}

\qayak is implemented with a Next.js frontend and a Python backend. The backend first extracts mono audio from each recording using FFmpeg and generates a verbatim, speaker-labeled transcript with Gemini 2.5 Pro~\cite{comanici2025gemini}. We obtain word-level timestamps using MMS forced alignment~\cite{pratap2024scaling} and refine them with Silero Voice Activity Detection (VAD)~\cite{silerovad}; these timestamps also determine the pauses between words. Following prior work~\cite{pataca2024caption}, we use audEERING's emotion regression model~\cite{Wagner2022DawnOT} to estimate arousal, valence, and dominance, which is normalized within each speaker using the median and Median Absolute Deviation. Speech rate is computed from CMUdict syllable counts~\cite{cmudict} and aligned speech durations. We use a change-point detection DP algorithm~\cite{truong2020selective} to partition speech into spans with relatively stable speaking rates, which are then normalized relative to each speaker's typical rate. For visual analysis, we sample the recording at 1 fps and prompt Gemini 2.5 Pro to log visible user actions, including the target interface element and resulting onscreen change. A greedy algorithm then identifies approximately 8 to 10 regions of concentrated activity. Gemini 2.5 Pro reads the action log, with each action tagged by its region, and divides the session into chapters: contiguous stretches of work anchored to one region (occasionally two), each with a title and a short summary. Code then checks that the chapters cover every action exactly once, without gaps or overlaps. Within each chapter, Gemini 2.5 Pro groups low-level actions into interaction spans, generates concise descriptions of each span, and identifies repetition, reversal, and abandonment patterns. All prompts used for transcription and visual analysis are provided in the supplementary material to support reproducibility.

\section{Statistical Analysis Details}
\label{app:stats}
Mixed-effects models were fitted in R with \texttt{lme4} and \texttt{lmerTest} using restricted maximum likelihood, with one observation per participant, interface, and outcome. We report two-sided Satterthwaite $t$-tests and pointwise 95\% confidence intervals, and treat numeric questionnaire ratings as approximately interval-scaled. Cue alignment regressions were fitted in Python's \texttt{statsmodels} with conventional standard errors and two-sided $t$-tests.

\end{document}